\documentclass{aa}
\usepackage{placeins}
\usepackage{graphicx}
\usepackage{txfonts}
\usepackage{todonotes}
\usepackage[normalem]{ulem}
\usepackage{amstext}
\usepackage[breaklinks=true]{hyperref}
\usepackage{xspace}
\usepackage{multirow}
\usepackage[utf8]{inputenc}

\usepackage{listings}
\makeatletter
\renewcommand*\aa@pageof{, page \thepage{} of \pageref*{LastPage}}
\makeatother

\newcommand{\orcit}[1]{\protect\href{https://orcid.org/#1}{\protect\includegraphics[width=8pt]{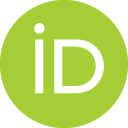}}}

\newcommand{\gdr}[1]{\gaia~DR#1\xspace}

\newcommand{\gaia}{\textit{Gaia}\xspace}

\newcommand{\bprp}{\ensuremath{G_{\rm BP}-G_{\rm RP}}\xspace}

\newcommand{\instref}[1]{\inst{\ref{inst:#1}}}
\authorrunning{M.~Bellazzini~et~al.}
\titlerunning{\gaia DR4: Synthetic photometry}

\begin{document} 

\title{\gaia Data Release 4: Synthetic photometry from Gaia BP/RP spectra and the \gaia-DR4 Synthetic Photometry Catalogue}
%
%
\author{
M.~Bellazzini\orcit{0000-0001-8200-810X}\instref{oabo}\fnmsep
\thanks{Corresponding author: M.~Bellazzini\newline
e-mail: \href{mailto:michele.bellazzini@inaf.it}{\tt michele.bellazzini@inaf.it}}
\and
P.~Montegriffo\orcit{0000-0001-5013-5948}\instref{oabo}
\and
F.~De~Angeli\orcit{0000-0003-1879-0488}\instref{ioa}
\and
R.~Andrae\orcit{0000-0001-8006-6365}\inst{\ref{inst:mpia},\ref{inst:dza}}
\and
D.~Ruz-Mieres\orcit{0000-0002-9455-157X}\instref{ioa}
\and
M.~Messineo\orcit{0000-0002-7198-1518}\ref{inst:oapa},\ref{inst:oabo}
\and
M.~Riello\orcit{0000-0002-3134-0935}\instref{ioa}
\and
D.~W.~Evans\orcit{0000-0002-6685-5998}\instref{ioa}
\and
J.~M.~Carrasco\orcit{0000-0002-3029-5853}
\inst{\ref{inst:fqa},\ref{inst:iccub},\ref{inst:ieec}}
\and
M.~Fouesneau\orcit{0000-0001-9256-5516}\instref{mpia}
\and
C.~Cacciari\orcit{0000-0001-5174-3179}\instref{oabo}
\and
G.~Altavilla\orcit{0000-0002-9934-1352}\inst{\ref{inst:oaroma},\ref{inst:asi}}
\and
P.~W.~Burgess\orcit{0009-0002-6668-4559}\instref{ioa}
\and
G.~Busso\orcit{0000-0003-0937-9849}\instref{ioa}
\and
S.~Marinoni\orcit{0000-0001-7990-6849}\inst{\ref{inst:oaroma},\ref{inst:asi}}
\and
E.~Pancino\orcit{0000-0003-0788-5879}\inst{\ref{inst:oafi},\ref{inst:asi}}
\and
M.~Rainer\orcit{0000-0002-8786-2572}\instref{oabre}
\and
N.~Sanna\orcit{0000-0001-9275-9492}\instref{oafi}
\and
M.~Tsantaki\orcit{0000-0002-0552-2313}\instref{oafi}
\and
A.~G.~A.~Brown\orcit{0000-0002-7419-9679}\instref{leiden}
\and
M.~Davidson\orcit{0000-0001-9271-4411}\instref{ifa}
\and
C.~Jordi\orcit{0000-0001-5495-9602}\inst{\ref{inst:iec}}
\and
L.~Palaversa\orcit{0000-0003-3710-0331}\inst{\ref{inst:zag},\ref{inst:ioa}}
\and
L.M.~Sarro\orcit{0000-0002-5622-5191}\instref{daie}
\and
R.~Sordo\orcit{0000-0003-4979-0659}\instref{oapd}
\and
F.~van~Leeuwen\orcit{0000-0003-1781-4441}\instref{ioa}
\and
N.~A.~Walton\orcit{0000-0003-3983-8778}\instref{ioa}
}

\institute{
INAF -- Osservatorio di Astrofisica e Scienza dello Spazio di Bologna, Via Gobetti 93/3, 40129 Bologna, Italy
\label{inst:oabo}
\and
Institute of Astronomy, University of Cambridge, Madingley Road, Cambridge CB3 0HA, UK\label{inst:ioa}
\and
Max-Planck-Institute for Astronomy, K\"onigstuhl 17, 69117 Heidelberg, Germany\label{inst:mpia}
\and
Deutsches Zentrum f\"ur Astrophysik, Postplatz 1, 02826 G\"orlitz, Germany\label{inst:dza}
\and
INAF -- Osservatorio Astronomico di Palermo, Piazza del Parlamento, 1, 90134 Palermo, Italy\label{inst:oapa}
\and
INAF -- Osservatorio Astrofisico di Arcetri, Largo E. Fermi, 5, 50125 Firenze, Italy\label{inst:oafi}
\and
INAF - Osservatorio Astronomico di Brera
via E. Bianchi 46, 23807 Merate (LC), Italy\label{inst:oabre}
\and
Space Science Data Center - ASI, Via del Politecnico SNC, 00133 Roma, Italy\label{inst:asi}
\and
Departament de F\'isica Qu\`antica i Astrof\'isica (FQA), Universitat de Barcelona (UB), Mart\'i i Franqu\`es, 1, 08028 Barcelona, Spain\label{inst:fqa}
\and
Institut de Ci\`encies del Cosmos (ICCUB), Universitat de Barcelona (UB), Mart\'i i Franqu\`es, 1, 08028 Barcelona, Spain\label{inst:iccub}
\and
Institut d'Estudis Espacials de Catalunya (IEEC), Edifici RDIT, Campus UPC, 08860 Castelldefels (Barcelona), Spain\label{inst:ieec}
\and
Institut d'Estudis Catalans (IEC), c. del Carme 47, 08001 Barcelona, Spain\label{inst:iec}
\and
INAF - Osservatorio Astronomico di Padova, Vicolo Osservatorio 5, 35122 Padova, Italy\label{inst:oapd}
\and
INAF -- Osservatorio Astronomico di Roma, via Frascati 33, 00078 Monte Porzio Catone (Roma), Italy\label{inst:oaroma}
\and
School of Physics \& Astronomy, University of Leicester, Leicester LE9 1UP, UK\label{inst:lei}
\and
Leiden Observatory, Leiden University, Einsteinweg 55, 2333 CC Leiden, The Netherlands\label{inst:leiden}
\and
Institute for Astronomy, School of Physics and Astronomy, University of Edinburgh, Royal Observatory, Blackford Hill, Edinburgh, EH9~3HJ, UK
\label{inst:ifa}
\and
INAF - Osservatorio Astronomico d'Abruzzo, Via Mentore Maggini, 64100 Teramo, Italy\label{inst:oate}
\and
Institut d'Astrophysique et de G\'eophysique, Universit\'e de Li\`ege, 19c, All\'ee du 6 Ao\^ut, 4000, Li\`ege, Belgium\label{inst:liege}
\and
Royal Observatory of Belgium, 3 avenue circulaire, 1180, Brussels, Belgium\label{inst:obsbe}
\and
Kavli Institute for Cosmology, Institute of Astronomy, Madingley Road, Cambridge, CB3 0HA, UK\label{inst:ifc}
\and
IAC - Instituto de Astrofisica de Canarias, Via L\'{a}ctea s/n, 38200 La Laguna S.C., Tenerife, Spain\label{inst:iac}
\and
Ruđer Bo\v{s}kovi\'c Institute, Bijeni\v{c}ka cesta 54, Zagreb, Croatia\label{inst:zag}
\and
Department of Artificial Intelligence, Universidad Nacional de Educación a Distancia, c/ Juan del Rosal 16, E-28040 Madrid, Spain\label{inst:daie}
}

\date{Received xxx 00, 2026; accepted xxx 00, 2026}

\abstract{As a by-product of absolute flux calibration of \gaia BP and RP (XP) spectrophotometry, synthetic photometry in any passband included in the spectral range 330~nm$\lesssim \lambda\lesssim$ 1050~nm can be obtained from XP spectra. In \gaia Data Release 4 (DR4), this capability is extended to the entire set of  1.8 billion \gaia sources having valid XP spectrophotometry, down to $G\lesssim 21.0$, while in \gaia-DR3 it was limited to $\simeq 220$~million sources having $G\le 17.65$. Here we explore the precision and accuracy of the XP synthetic photometry (XPSP) that can be obtained from \gaia-DR4 XP spectra by comparison with external high-quality photometry from ground or space based surveys. We show that both the accuracy and the precision of XPSP has significantly improved with respect to \gaia-DR3
The process of standardisation of XPSP is also described. Polynomial transformations as a function of colour and magnitude are applied to the raw XPSP to reproduce with high fidelity (median accuracy within a few millimag) the magnitudes in a given photometric system as defined by the standard stars of a selected reference sample. Both raw and standardised XPSP can be generated from the public data using the {\tt GaiaXPy} public software. To ease the use of standardised XPSP as an unprecedentedly dense all-sky set of secondary photometric standard stars we provide the \gaia-DR4 Synthetic Photometry Catalogue (GSPC), accessible through the \gaia archive. The \gaia-DR4 GSPC provides standardised magnitudes for about half a billion of selected secondary standards in the following photometric systems: UBVRI Johnson-Kron-Cousins, ugriz Sloan Digital Sky Survey, and Hubble Space Telescope Advanced Camera for Surveys Wide Field Channel, limited to the F606W and F814W magnitudes. All-sky catalogues of secondary standard stars are provided also for the grizy PanSTARRS-1 system and for the grizY Dark Energy Camera Six-Year system.} 

\maketitle
\nolinenumbers

\section{Introduction}\label{sec:intro}

In the third Data Release \citep[\gdr3,][]{DR3-DPACP-185} of the \gaia mission 
\citep{DR1-DPACP-18}, operated by the European Space Agency (ESA), wavelength and flux calibrated spectra obtained with the BP and RP spectrophotometers were released for the first time \citep{EDR3-DPACP-118, EDR3-DPACP-120}.
An obvious by-product of such BP and RP (XP hereafter) spectra and of their external calibration \citep{EDR3-DPACP-120} was the synthetic photometry in any passband included in the XP spectral range  330~nm$\le \lambda\le$ 1050~nm \citep{DR4-DPACP-287}\footnote{The actual wavelength range in which externally calibrated XP spectra are provided is 335~nm$\le \lambda\le$ 1020~nm, but we verified that XPSP over the entire senstivity range of the XP spectrometers can be safely obtained, at least for wide passbands. See, however, Sect.~\ref{sec:compa} for some caveat.}. 
XP synthetic photometry (XPSP) can be obtained in the usual way \citep{Bessel05} from calibrated XP spectra but also in a more direct way from mean XP spectra and the \gaia instrument model (IM), taking advantage of the particular form in which the spectra are provided in the \gaia archive, i.e. as a set of coefficients of a given set of basis functions \citep{EDR3-DPACP-118, EDR3-DPACP-120}. XPSP can be computed using the software tool dedicated to the retrieval and manipulation of the XP spectra, {\tt GaiaXPy}\footnote{\url{https://gaia-dpci.github.io/GaiaXPy-website/}} \citep{EDR3-DPACP-118, RuzMieres2026, DR4-DPACP-287}. The synthetic photometry from XP spectra as a standard value-added \gaia data product was introduced and discussed in detail in a dedicated \gaia DR3 performance verification paper \citet{DR3-DPACP-93}.

XPSP plays three fundamental roles as a \gaia product. First, it provides the opportunity for extensive exploration of the accuracy and precision of XP spectra. Spectral libraries with appropriate accuracy and wavelength coverage are rare and typically limited to a few tens of stars. On the other hand, modern wide-field surveys, like, e.g. the Sloan Digital Sky Survey \citep[SDSS][]{York2000}, or the  Panoramic Survey Telescope And Rapid Response System 1 \citep[PanSTARRS-1, PS1 hereafter,][]{panstarrs1}, provide high-quality multi-band photometry for million of stars over large ranges in colour and magnitude to compare with, allowing large-scale validation of XP spectrophotometry \citep[see, e.g.,][]{EDR3-DPACP-120, DR3-DPACP-93, DR4-DPACP-287}. Second, it supplies high-precision, space-based flux-calibrated photometry for hundreds of million stars over the entire sky, with spatial homogeneity at the level of a few millimag \citep{EDR3-DPACP-120, huang_spatial, DR4-DPACP-287}, in any desired set of passbands enclosed in the XP spectral range \citep[with the limitations described in][]{DR3-DPACP-93}. In this way, it provides a direct fundamental benchmark for the photometric calibration and/or validation of other optical survey/instrument, ground or space based \citep[see][and references therein, for some especially remarkable examples of this use case]{onken24,martin24,munaretto25}. Third, it can be a convenient mean to extract scientific information from the XP spectra, as shown, for example, by \citet{andrae23,bellaz23,martin24,bellaz24}. 

While \gaia-DR3 XPSP was limited to the $\simeq 220$ million sources for which XP spectra were released (sources brighter than $G=17.65$, with some minimal exception), in \gaia-DR4 \citep{DR4-DPACP-297} it can be obtained for all the 1.8 billion sources for which valid XP spectra have been made available \citep[down to G$\simeq 21.0$, see ][for a discussion on completeness]{DR4-DPACP-282}. The amount of data to be combined in the final XP mean spectra has nearly doubled: DR3 was based on the observations collected in the first 34 months of the mission operations, while DR4 extends to the first 66 months of operations, the entire extent of the nominal mission \citep[][note however that additional $\simeq 5$ years of measures acquired during the extension of the \gaia mission are being currently reduced and the entire dataset will be released in the final \gaia-DR5]{DR4-DPACP-297}. The internal and external calibration of XP spectra has been also improved with respect to DR3, for the large majority of DR4 sources \citep{DR4-DPACP-282, DR4-DPACP-287}\footnote{In particular this is strictly true for $G>12.0$ stars, while for brighter stars this is true only for measures obtained with the BP spectrometer \citep[][]{DR4-DPACP-287}. The issues related to the calibration of stars in the regime were gates are activated in the acquisition of BP and RP observations to avoid saturation of the detector are discussed in \citet{DR4-DPACP-282, DR4-DPACP-287}. In this paper we mainly focus on $G>12.0$ stars.}. Finally, new samples of high-quality photometry to compare XPSP with has become available since  \gaia-DR3. Therefore it is worth presenting the performance and limitations of the XPSP that is released in \gaia-DR4.

In \gaia-DR3 we used some especially suitable reference sample (RS) of external photometry for a second stage calibration of XPSP aimed at the high-fidelity reproduction of a given photometric system as defined by the standard stars of the RS. In this context, we denote this process with the term `standardisation' and we refer to the XPSP transformed in this way as to `standardised' XPSP (in contrast with raw XPSP). Standardisation has been performed for several photometric systems also in \gaia DR4, albeit with a different method with respect to DR3.

Finally, to make easier the use of standardised XPSP as a dense all-sky source of secondary standard stars, we provide catalogues of selected secondary standard stars for some widely used photometric systems. The \gaia-DR4 Sythetic Photometry Catalogue (GSPC-DR4) catalogue, accessible from the \gaia archive, contains up to $\sim 500$ million stars with typical photometric precision ranging from $\le 0.01$~mag to $\le 0.03$~mag, depending on the brightness of the stars. For these stars, the GSPC-DR4 provides the following set of standardised magnitudes: JKC UBVRI, SDSS ugriz, and HST ACS-WFC F606W and F814W. Additional all-sky catalogues of standardised photometry, with the same selections ad the GSPC-DR4, are provided also for the PS1 grizy and DES-Y6 grizY systems. 

The present paper is aimed at illustrating the \gaia-DR4 XPSP and the associated products briefly introduced above. In Sect.~\ref{sec:compa} we show some comparison between raw XPSP and external photometry of suitable Validating Samples (VS) to give a quantitative view of the precision and accuracy that can be achieved with DR4 data and on the improvement with respect to \gaia-DR3, for both wide band (FWHM$\gtrsim 50$~nm, typically FWHM$\simeq 100$~nm) and medium/narrow band (FWHM$\lesssim 20$~nm) photometry. In Sect.~\ref{sec:standa} the process of standardisation adopted in DR4 are described, reporting on the typical precision and accuracy of standardised photometry. In Sect.~\ref{sec:access} we provide guidelines for retrieving and selecting \gaia DR4 XPSP. The \gaia GSPC-DR4 catalogue is also presented, as well as other data products that we make publicly available.
Finally, in Sect.~\ref{sec:summa} we summarise the content of the paper, we provide some suggestions and examples of possible XPSP applications, and we briefly consider the future perspectives of \gaia XPSP in view of \gaia-DR5, when the amount of accumulated data will nearly double with respect to DR4, and the calibration will be further improved.  In Appendix~\ref{sec:app_standa} we  present additional material on the standardisation of various photometric systems that are not discussed in the main text, and in Appendix~\ref{sec:app_nonlin} we briefly compare the trends of $\Delta \rm mag$ with $G$ magnitude in different systems and passbands. 
In Appendix~\ref{sec:app_vs} we describe in detail the VS and RS used throughout the paper. In Appendix~\ref{sec:app_gaiaxpy} we provide some example of the useof {\tt GaiaXPy} to retrieve DR4 XPSP. Appendix~\ref{sec:app_ack} provides the full acknowledgment section and, in Appendix~\ref{sec:acronyms} we provide a list of the acronyms used.

While from \gaia DR3 to \gaia DR4 the extension of the available sample, the accuracy and precision of XPSP have significantly improved, most of the discussion provided in \citet{DR3-DPACP-93} is still valid, at least qualitatively. For all the aspects not directly treated in this paper we recommend the reader to refer to \citet[][for example, for the discussion about the relation between the band width and the local spectral resolution of XP spectra]{DR3-DPACP-93}. The intrinsic limitations of XPSP are also discussed there. Here it may be useful to recall that XPSP is based on the IM for the mean XP spectra of stars and, consequently, it is intended to work on the mean spectra of isolated point sources \citep{EDR3-DPACP-120, DR4-DPACP-282, DR4-DPACP-287}. Therefore, XPSP is undefined for epoch spectra and ill-defined for mean spectra of variable or extended sources.

\section{\gaia DR4 synthetic photometry}
\label{sec:compa}

\subsection{Broad band photometry}
\label{sec:broadband}

\begin{figure}[h]
\includegraphics[width=\columnwidth]{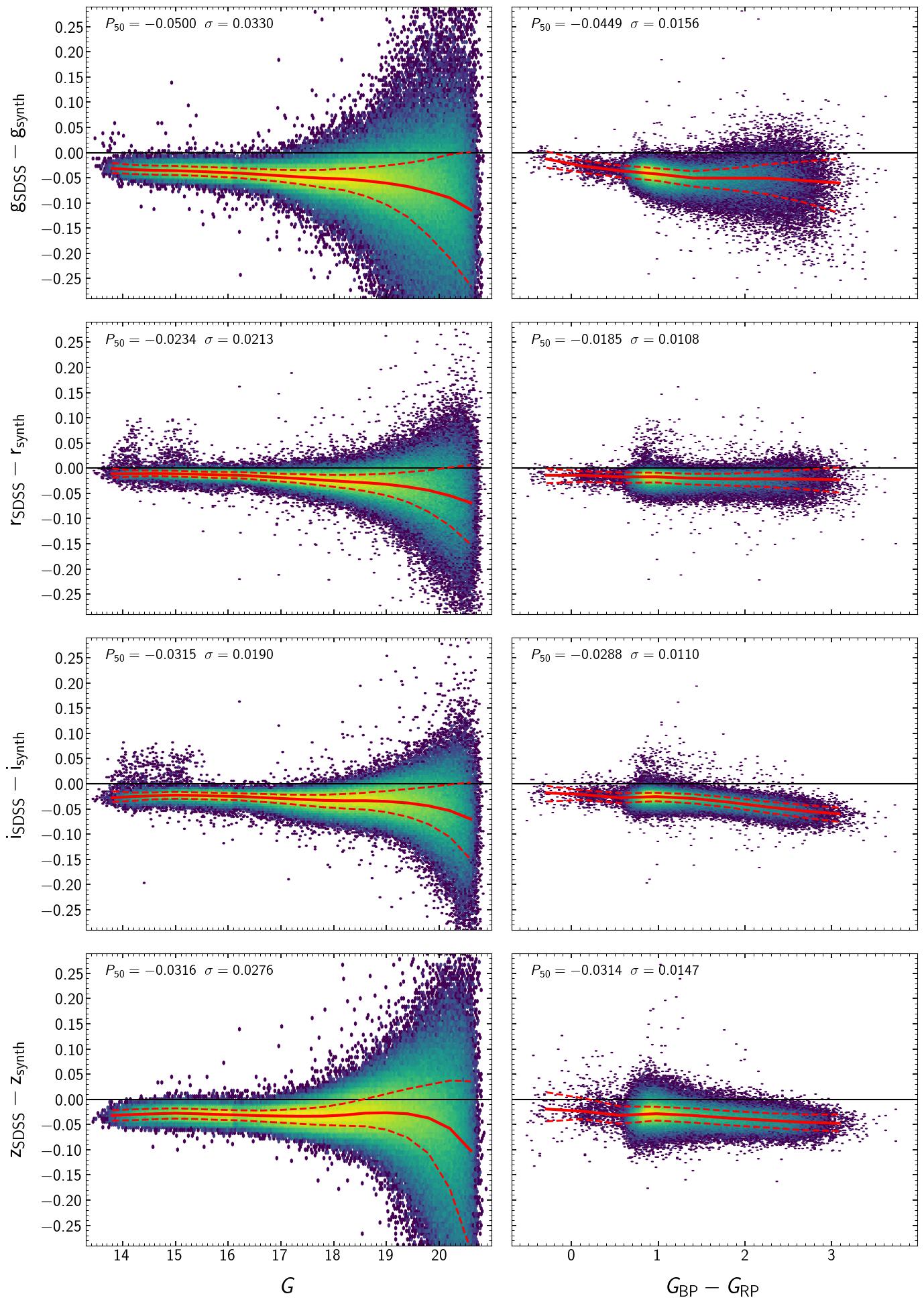}
\caption{Comparison between the raw XPSP (suffix "synth") magnitudes and their corresponding reference magnitudes from the SDSS VS from \citet[][see Appendix~\ref{sec:app_vs}]{Thanjavur2021},  for the g, r, i, and z magnitudes. In the left column of panels the $\rm {\rm \Delta ~mag}$ is plotted as a function of $G$ magnitude for the entire VS, while in the right column  is plotted as a function of $G_{BP}-G_{RP}$ colour only for stars brighter than $G=18.5$. The colour-coding traces the logarithm of the local density.
The red continuos lines are the running median computed over 0.4~mag bins, the red dashed lines are the running 16th and 84th percentiles computed over the same bins. 
In each panel P$_{50}$ of and $\sigma = 0.5(P_{84}-P_{16})$ for the entire sample condidered in the panel are reported.}
\label{fig:sdss_raw}
\end{figure}

Figure~\ref{fig:sdss_raw} displays the comparison between the raw \gaia DR4 XPSP in the SDSS g, r, i, and z passbands and the corresponding measures from the external SDSS VS described in detail in  Appendix~\ref{sec:app_vs}, extracted from \citet{Thanjavur2021}. In this plot, as well in all the following plots in which we show similar comparisons, the difference $\rm {\rm \Delta ~mag}$ between the reference magnitude $\rm  mag_{ref}$ from the VS and the XPSP magnitude $\rm mag_{synth}$, defined as

\begin{equation}
    \rm {\rm \Delta ~mag} = mag_{ref} - mag_{synth} 
\end{equation}

is plotted as a function of the $G$ magnitude (left columns of panels) and of the \bprp colour (right column of panels), with points colour-coded according to the local density.

The running median (P$_{50}$) and the running 16th (P$_{16}$) and 84th percentiles (P$_{84}$) of the local 
$\rm {\rm \Delta ~mag}$ distribution, computed over 0.4~mag wide bins, are plotted in each panel. The median traces the accuracy and $\sigma = 0.5(P_{84}-P_{16})$, a proxy for the standard deviation, the precision to which the reference photometry is reproduced by XPSP \citep[see][]{DR3-DPACP-93}. For both quantities, what we measure here is the combined contribution of the two photometric sources. In general, VS are expected to be the main limiting factor for precision, for magnitudes significantly brighter than the \gaia limiting magnitude.
Indeed, comparing errors on individual griz magnitudes\footnote{Flux (magnitude) uncertainties for DR4 XPSP have been subject to the same empirical re-calibration described in detail in Sect.~2.1 of \citet{DR3-DPACP-93}.}  \citep[][]{DR3-DPACP-93, EDR3-DPACP-120} for the SDSS VS, it turned out that for stars brighter than $G=$16.5 - 17.5 (depending on the considered passbands) photometric errors are smaller for XPSP magnitudes than for reference magnitudes while the opposite is true in the fainter range, with XPSP errors dominating the budget for $G\gtrsim 19.5$.
Individual photometric errors are themselves uncertain, hence it may advisable refraining to draw firm quantitative conclusions on the basis of the behaviour described above, however, the emerging trend appears reasonable. 

While in the panels of Fig.~\ref{fig:sdss_raw} displaying $\rm {\rm \Delta ~mag}$ as a function of $G$ all the VS stars are plotted, those with $\rm {\rm \Delta ~mag}$ as a function of \bprp colour are limited to stars with $G\le 18.5$, to highlight the trends with colour, as in this range the trends with magnitude are weak  and the dependency on colour can be better appreciated \citep[see also][and Appendix~\ref{sec:app_nonlin}]{DR4-DPACP-287}.

Indeed, Fig.~\ref{fig:sdss_raw} shows that in all the considered passbands, for $G\le 18.5$ the median $|\rm {\rm \Delta ~mag}|$ is virtually constant, either as a function of $G$ and as a function of \bprp. At fainter magnitudes a sizeable non-linearity effect arise, with $\rm mag_{synth}$ being systematically fainter than $\rm mag_{ref}$, with median amplitude increasing with $G$ and reaching  $\simeq 0.05$~mag at the faint limit of the VS ($G\simeq 20.8$). This is a well-known issue affecting \gaia spectrophotometry \citep{DR4-DPACP-287} but not the \gaia integrated photometry \citep{DR4-DPACP-281}. In \gaia DR3 it was referred to as "the hockeystick effect" \citep{EDR3-DPACP-120,DR3-DPACP-93}. Here we prefer to drop this name, that is somehow phenomenologic. It will be shown below that the impact of this problem has been significantly mitigated with respect to \gaia DR3 \citep[see also][]{DR4-DPACP-282}. However, a very small non-linearity trend (typical amplitude $\lesssim 0.01$~mag) is observed to arise already for $G\gtrsim 16.0$. We illustrate in detail the effect in Appendix~\ref{sec:app_nonlin}, where we compare the trends with $G$ magnitude across the passbands and VS.

The \bprp vs. $\rm {\rm \Delta ~mag}$ plots in the right column of Fig.~\ref{fig:sdss_raw} show that any residual trend with colour is quite weak, virtually null in r and z bands, and with total amplitude $\lesssim 0.03$~mag in i and $\lesssim 0.05$~mag in g. It is worth noting that in all the cases the overall scatter is limited to $\sigma <0.02$~mag.

\begin{figure}
\includegraphics[width=\columnwidth]{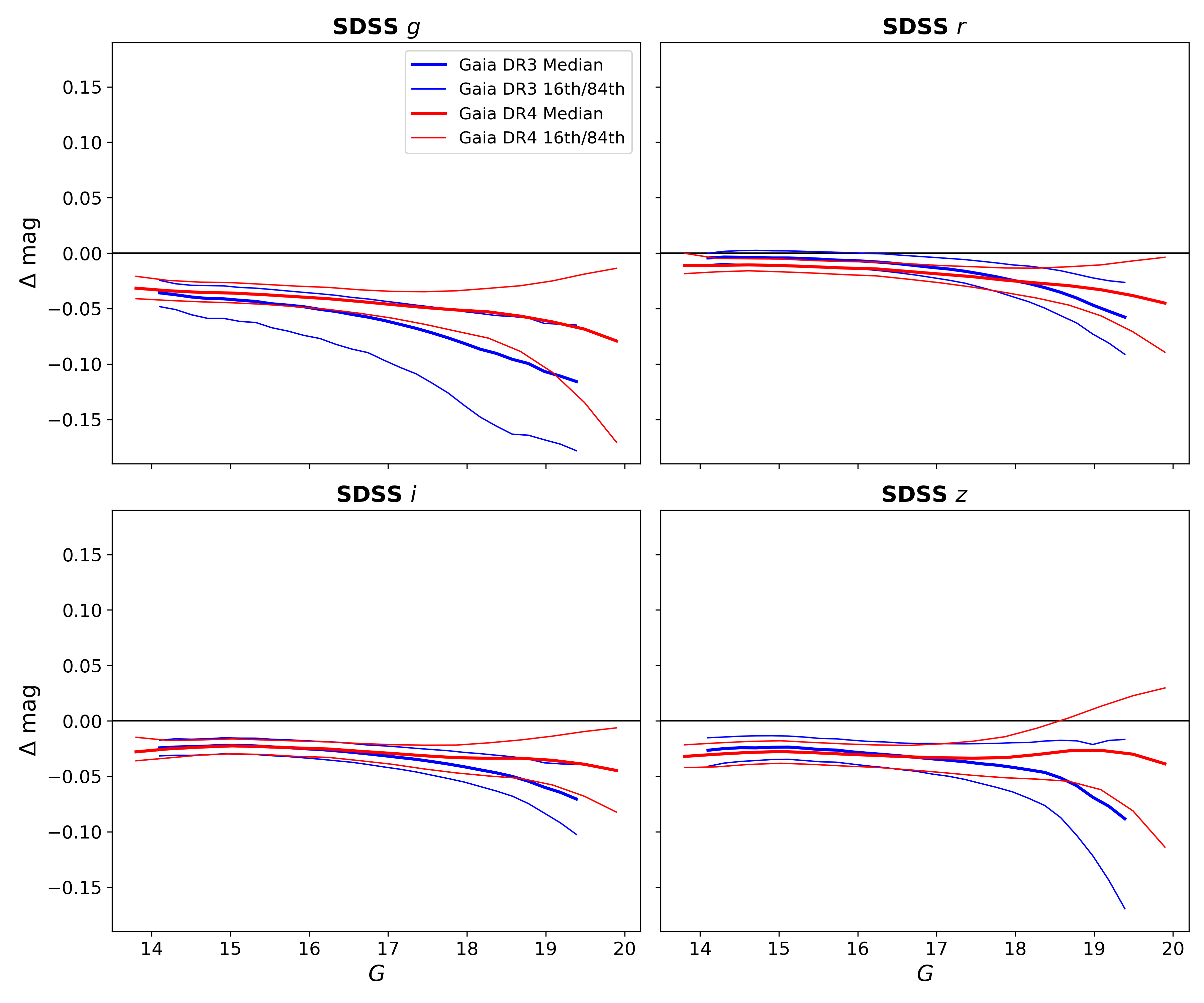}
\caption{Median, P$_{16}$ and P$_{84}$ residuals as a function of $G$ magnitude from Fig.~\ref{fig:sdss_raw}, in red, are compared with the same quantities from DR3 XPSP \citep{DR3-DPACP-93}, in blue, to display the improvement in accuracy and precision.}
\label{fig:sdss_dr3dr4comp}
\end{figure}

\begin{figure}
\includegraphics[width=\columnwidth]{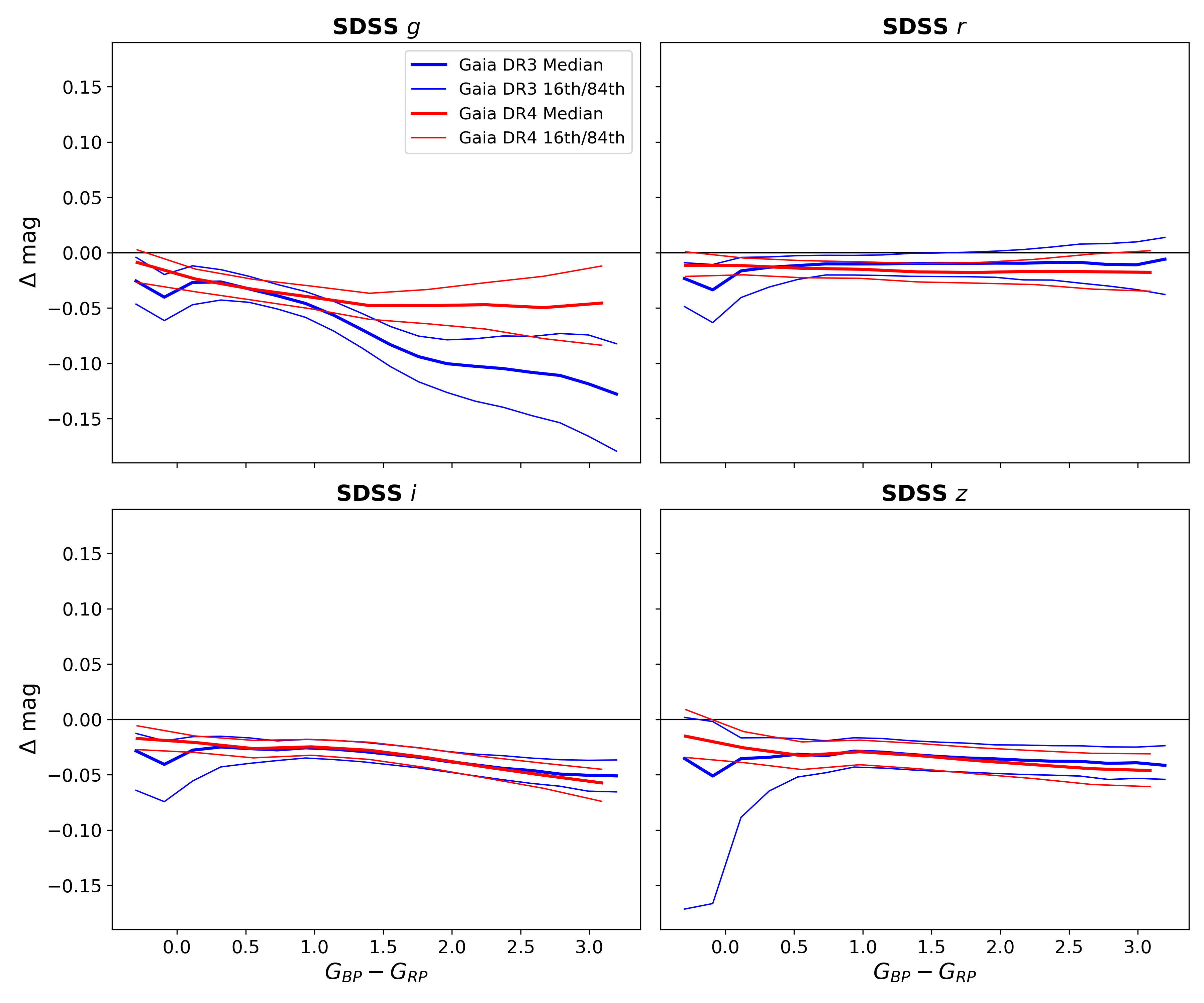}
\caption{Median, P$_{16}$ and P$_{84}$ residuals as a function of $G_{BP}-G_{RP}$ colour from Fig.~\ref{fig:sdss_raw}, in red, are compared with the same quantities from DR3 XPSP \citep{DR3-DPACP-93}, in blue, to display the improvement in accuracy and precision. The comparison is limited to stars with $G<17.65$.}
\label{fig:sdss_dr3dr4comp_col}
\end{figure}

The improvement in the quality of XP spectrophotometry and, consequently, in the XPSP, from \gaia DR3 to \gaia DR4 can be appreciated by the comparison of the P$_{50}$, P$_{16}$ and P$_{84}$ lines from the two data releases displayed in Fig.~\ref{fig:sdss_dr3dr4comp} as a function of $G$ magnitude.
Please note that the comparison refers virtually to the same VS, the main difference between the DR3 and DR4 cases being the fainter limiting magnitude adopted in the latter (see Appendix~\ref{sec:app_vs}).
The most significant improvement occurred in the most problematic band, i.e. the g band \citep[see][for discussion]{DR3-DPACP-93}. In DR4 a better accuracy has been achieved at any G, with a strong mitigation of the non-linearity at $G\gtrsim 18.0$. The range between P$_{16}$ and P$_{84}$ is also remarkably reduced, by a factor of $\sim 2.0$. 
In the other passbands the improvement is hardly discernible even in this scale, but it is present (see Sect.~\ref{sec:summa_raw}). Probably we are near the threshold where any further increase in the precision is limited by the VS. However, the mitigation of the non-linearity for $G\gtrsim 18.0$ is evident in all the cases. 

The same comparison as a function of \bprp colour is shown in Fig.~\ref{fig:sdss_dr3dr4comp_col}, where the DR4 median and percentile lines have been computed on the subsample with $G<17.65$ for consistency with their DR3 counterparts.
Also in this case the improvement is large in the g band, especially in the accuracy at very red colours, where $\rm \Delta mag$ moved closer to zero by $\simeq 0.05$~mag. The progress in the other three bands is minimal except for \bprp$\lesssim 0.5$ where both the accuracy and the precision have significantly improved in DR4.

\begin{figure}[h]
\includegraphics[width=\columnwidth]{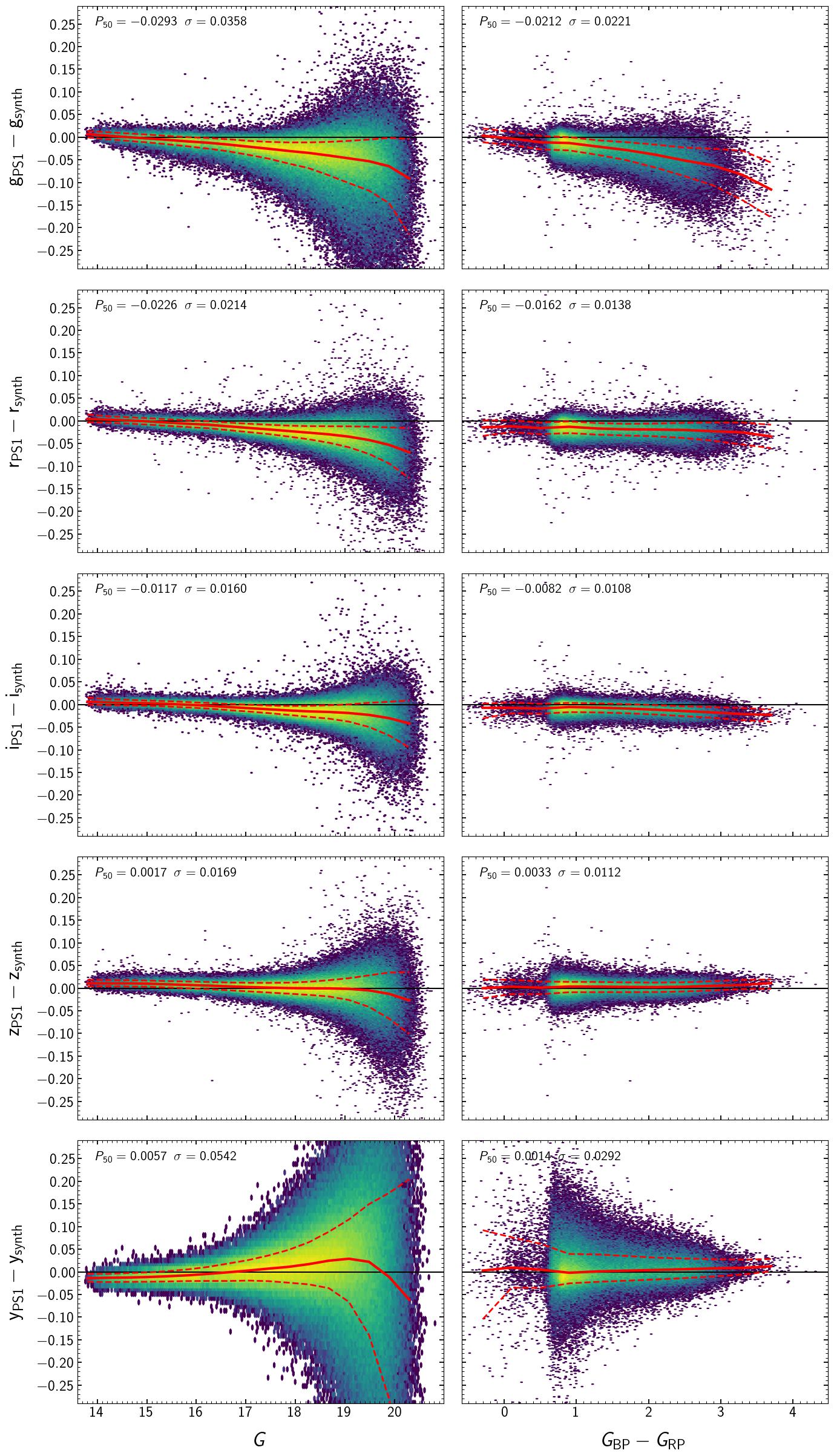}
\caption{Comparison between the raw XPSP magnitudes and their corresponding reference magnitudes from the PS1 VS from \citet[][see Appendix~\ref{sec:app_vs}]{Magnier2020}, for the g, r, i, z, and y magnitudes. The arrangement of the figure and the meaning of the symbols are the same as in Fig.~\ref{fig:sdss_raw}.}
\label{fig:ps1_raw}
\end{figure}

\begin{figure}[h]
\includegraphics[width=\columnwidth]{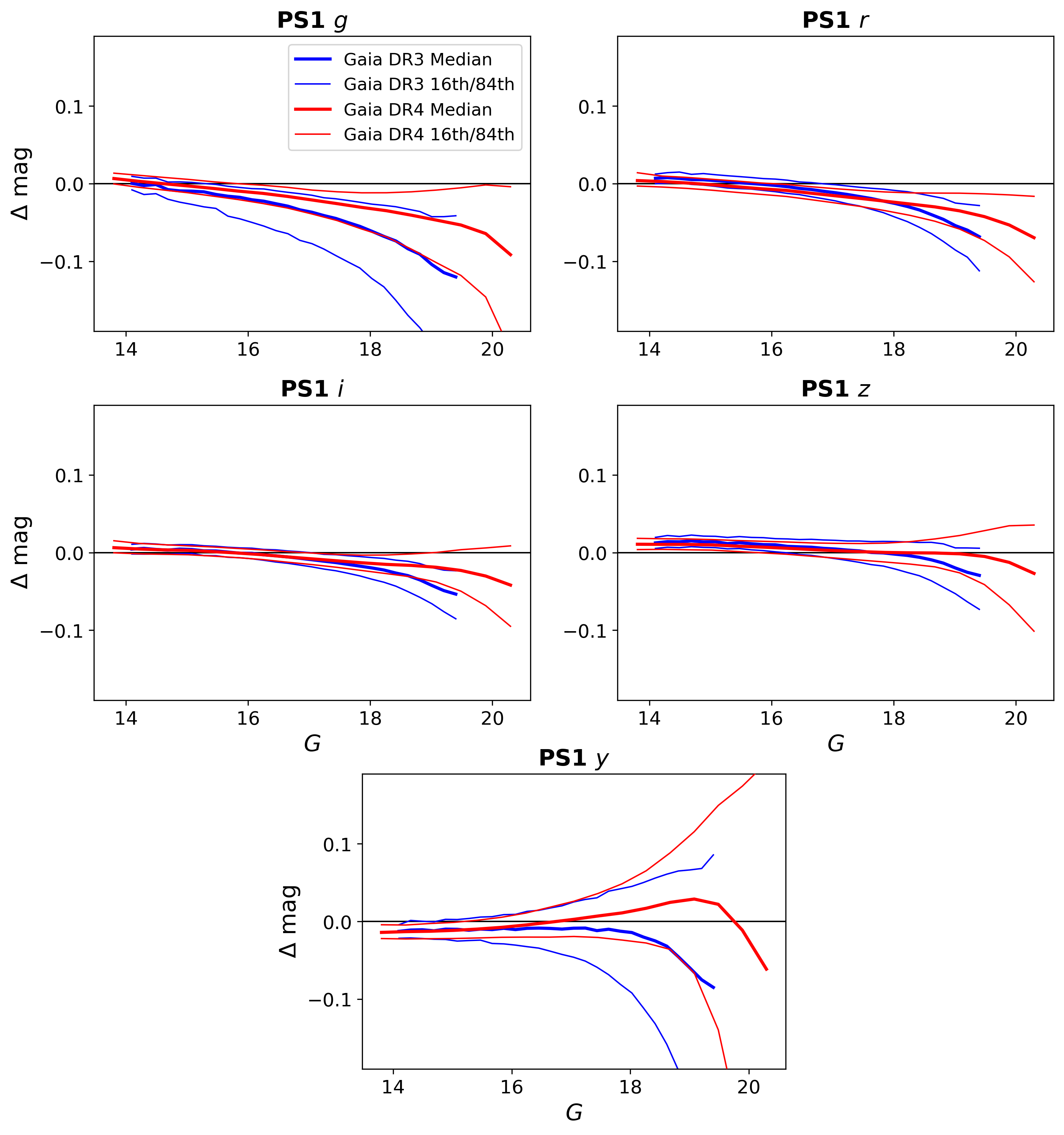}
\caption{Median, P$_{16}$ and P$_{84}$ residuals as a function of $G$ magnitude from Fig.~\ref{fig:ps1_raw}, in red, are compared with the same quantities from DR3 XPSP \citep{DR3-DPACP-93}, in blue, to display the improvement in accuracy and precision.}
\label{fig:ps1_dr3dr4comp}
\end{figure}

\begin{figure}[h]
\includegraphics[width=\columnwidth]{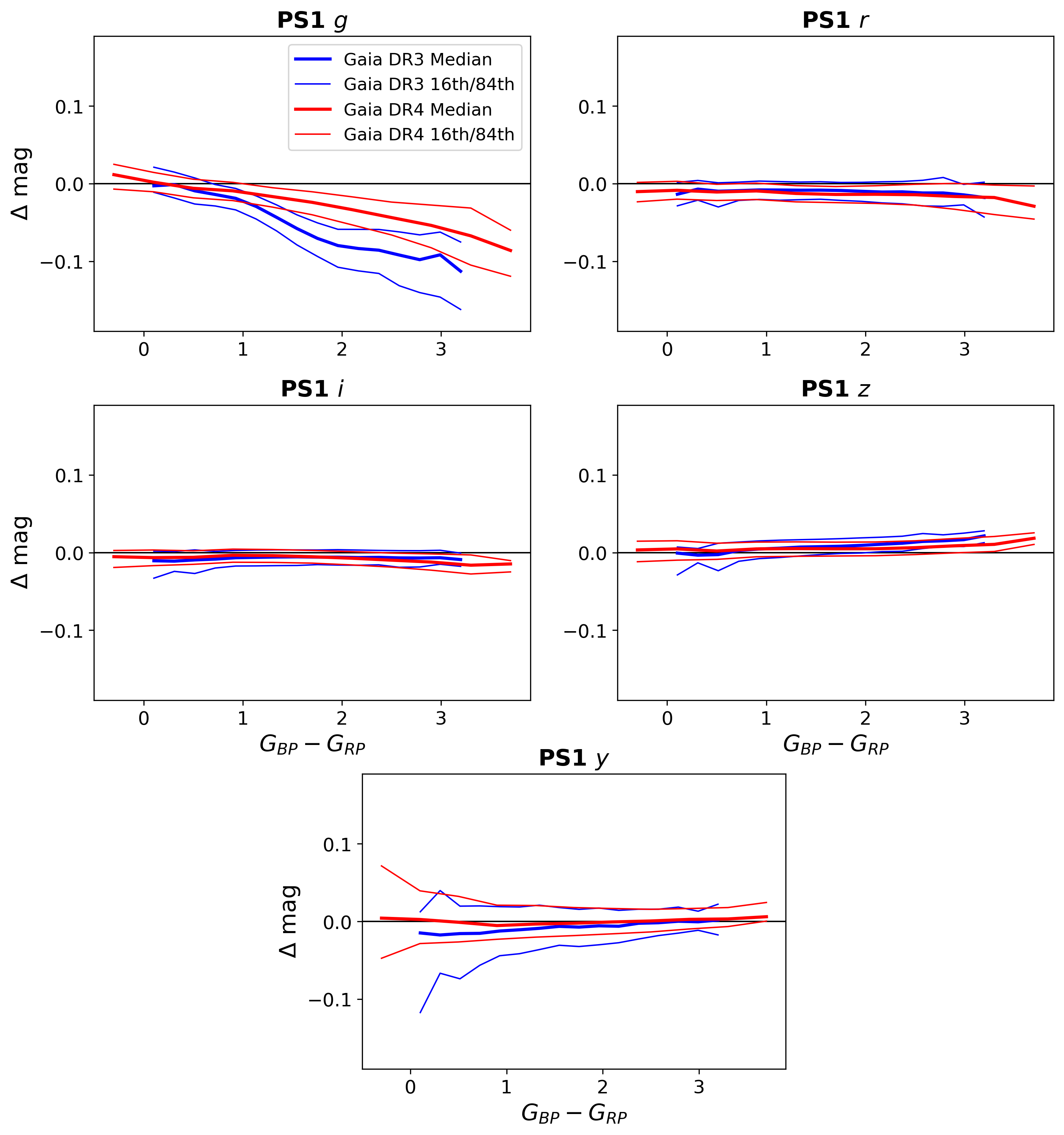}
\caption{Median, P$_{16}$ and P$_{84}$ residuals as a function of $G_{BP}-G_{RP}$ colour from Fig.~\ref{fig:ps1_raw}, in red, are compared with the same quantities from DR3 XPSP \citep{DR3-DPACP-93}, in blue, to display the improvement in accuracy and precision.The comparison is limited to stars with $G<17.65$.}
\label{fig:ps1_dr3dr4comp_col}
\end{figure}

Very similar results are obtained for the comparison with the PS1 VS \citep[Appendix~\ref{sec:app_vs}, extracted from][]{Magnier2020}. The distribution of $\rm {\rm \Delta ~mag}$ as a function of $G$ and \bprp is shown in Fig.~\ref{fig:ps1_raw} and the comparison between DR3 and DR4 in Fig.~\ref{fig:ps1_dr3dr4comp} and Fig.~\ref{fig:ps1_dr3dr4comp_col}, with the same  arrangement and symbols used above. There are two points that may be especially worth noting in Fig.~\ref{fig:ps1_raw}. First, comparing the median trends as a function of colour for the PS1 i and z bands, remarkably flat near $\rm {\rm \Delta ~mag}=0.0$, with their SDSS counterparts in Fig.~\ref{fig:sdss_dr3dr4comp_col}, may suggest that the tiny differences and trends between XPSP and reference SDSS photometry can be attributed to a small inaccuracy in the SDSS absolute calibration. Second, the excellent match in the PS1 y band achieved in DR4 XPSP over the entire colour range spanned by the VS is particularly remarkable, considering that the profile of this band samples the very red edge of the XP response, with a small tail reaching $\lambda=1088$~nm, beyond the RP red limit\footnote{The comparison with the DES-Y6 photometry in the Dark Energy Survey \citep[][DES]{abbott18} Y filter, whose red edge is located at 1070~nm, is much worse, both in terms of accuracy, with median $\rm {\rm \Delta ~mag}$ reaching $\gtrsim 0.1$~mag, and of precision, with overall $\sigma= 0.125$~mag. In contrast with the good results obtained in $\rm y_{PS1}$, this may suggest that the XPSP performances for passbands reaching the red edge of the XP response may depend on the actual profile of the filter transmission curve.}.

In this section we show the comparison of raw XPSP with reference photometry only for the SDSS and PS1 VS since (a) they are well representative of the performances obtained for wide band photometry in the range $\lambda \gtrsim 400$~nm, and (b) they allow a direct comparison with DR3 XPSP. Analogous comparisons for the Johnson-Kron-Cousins (JKC) system \citep[Landolt VS][]{Pancino_Landolt} and for the Dark Energy Survey Six-Year Calibration Stars system \citep[DES-Y6 VS][]{DESY6}, as well as for Hipparcos and Tycho~2 photometry are presented in \citet{DR4-DPACP-287}, to validate XP spectrophotometry and discussing in detail the improvements with respect to DR3.

Unfortunately, we are not aware of a suitable VS including reliable and extensive photometry in a passband sampling the optical spectra for $\lambda \lesssim 400$~nm whose transmission profile does not exceed the blue limit of the BP transmission at $\simeq 330$~nm \citep[see][for a detailed discussion; as done in that paper, in the following we will refer to passbands sampling the $\lambda \lesssim 400$~nm range as UV passbands]{DR3-DPACP-93}. As a consequence, spectrophotometry in that very blue wavelength range cannot be properly validated using XPSP \citep[but see][]{DR4-DPACP-287}. In Sect~\ref{sec:standa_u} we will show that photometry of UV passbands slightly exceeding the 330~nm limit can be standardised under certain conditions, as  done in DR3 \citep{DR3-DPACP-93}.

\subsection{Medium/narrow width XPSP and alternative inverse basis functions}
\label{sec:companar}

\begin{figure}
\begin{center}
\includegraphics[width=0.8\columnwidth]{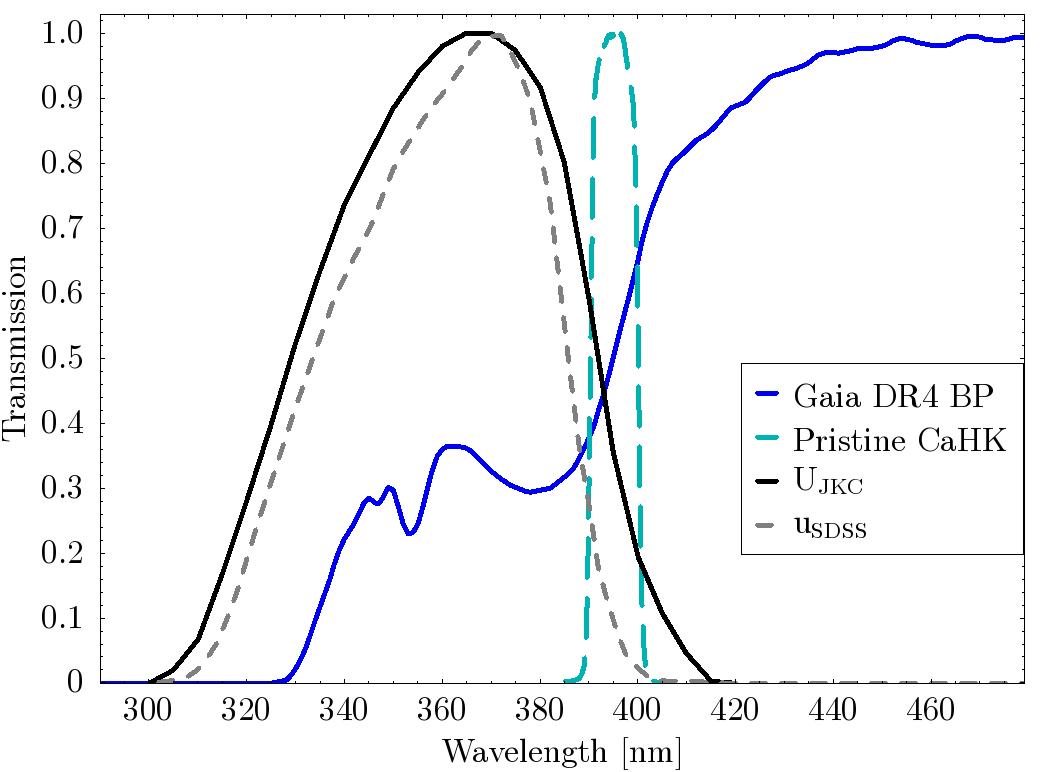}
\caption{Transmission profiles of the Pristine CaHK filter compared with the BP, U$_{JKC}$ and u$_{SDSS}$ transmission profiles.}
\label{fig:pristine_filter}
\end{center}
\end{figure}

The Pristine survey \citep{starke17,martin24,pristine_dr2} has been very successful in measuring the metallicity of large numbers of old stars in the very metal-poor regime by means of photometry through a narrow band filter (FWHM$\simeq 10$~nm) centred on the strong Ca H and K lines (at 393.3~nm and 396.9~nm, respectively). The Pristine CaHK filter is particularly interesting in the present context since it samples a portion of the XP range between 400~nm and 380~nm where the BP response curve displays a very sudden drop, as it can be appreciated in Fig.~\ref{fig:pristine_filter}.

\begin{figure}
\includegraphics[width=\columnwidth]{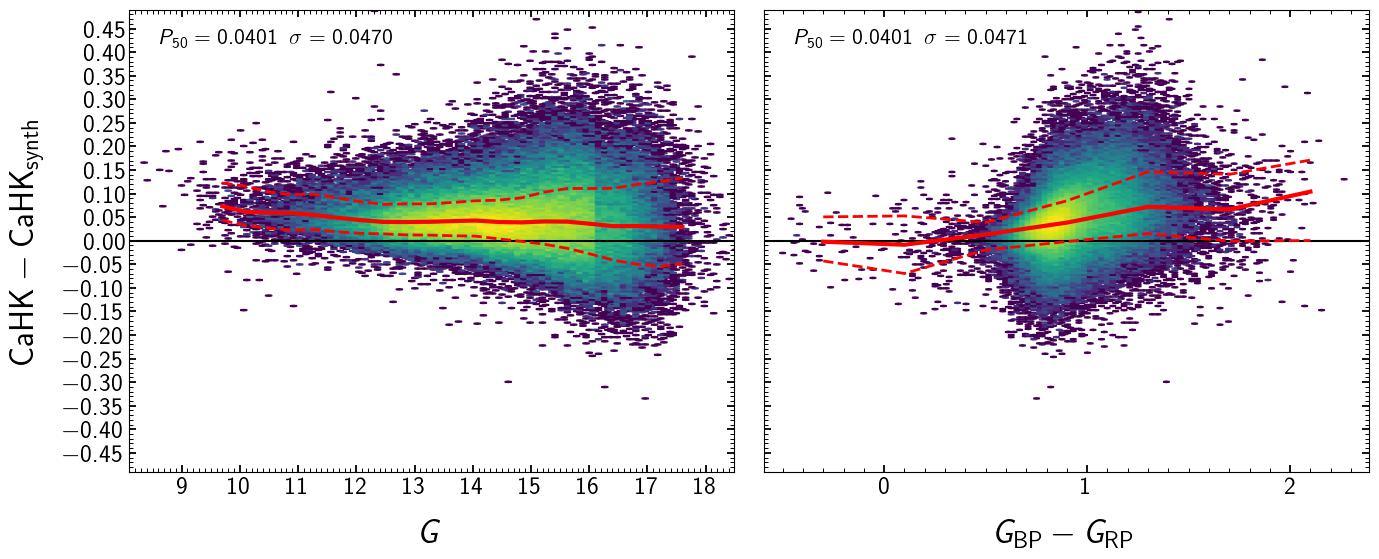}
\includegraphics[width=\columnwidth]{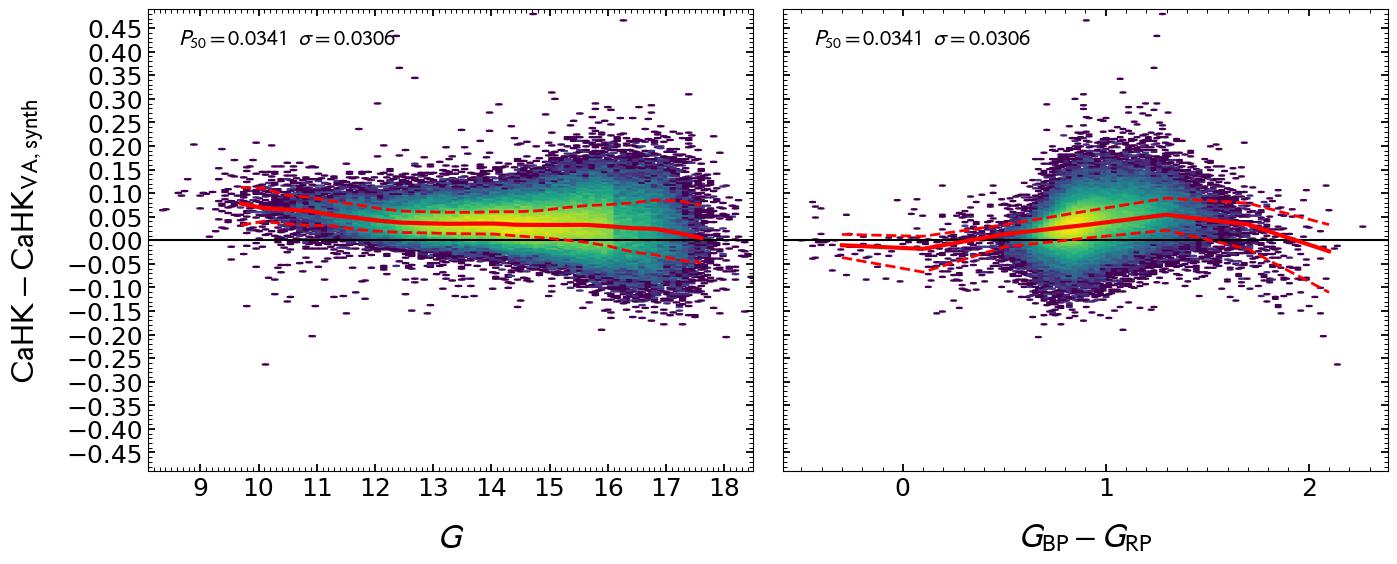}
\caption{Comparison between raw XPSP and reference photometry in the Pristine CaHK passband for the stars in the Pristine VS described in Appendix~\ref{sec:app_vs}. Upper panels: the XPSP photometry is obtained with basic basis functions. 
Lower panels: the XPSP photometry is obtained with VA basis functions.
The arrangement of the figure and the meaning of the symbols are the same as in Fig.~\ref{fig:sdss_raw}.}
\label{fig:pristine_delta}
\end{figure}

Hence, the comparison with the reference photometry provided by Pristine DR2 \citep[][see Appendix~\ref{sec:app_vs}, for details on the adopted VS]{pristine_dr2} gives us an excellent opportunity to test and validate narrow-band DR4 XPSP in a critical spectral range. The upper panels of Fig.~\ref{fig:pristine_delta} show that the reference CaHK photometry is well reproduced by XPSP, with a trend with colour whose amplitude is $\lesssim 0.05$~mag. Indeed, we were able to reach a median accuracy of $\simeq \pm 0.01$~mag after standardisation, in the colour range where CaHK photometry is used to derive metallicity (see Sect.~\ref{sec:standa}). The typical precision is significantly worse than that measured for SDSS and PS1 magnitudes shown above ($\lesssim 0.07$~mag vs. $\lesssim 0.01$~mag for $G\le 16.0$), likely due to the factor of about 10 in the ratio of the profile widths, with a consequent decrease of detected signal at fixed exposure time.

In \citet{DR4-DPACP-287}, in addition to the main set of inverse bases required to get externally calibrated spectra (``basic'' in the nomenclature adopted in {\tt GaiaXPy}\footnote{The kind of inverse bases to be adopted to obtain externally calibrated XP spectra or XPSP with {\tt GaiaXPy} is selected by means of the parameter {\tt basis\_type} that can take the values {\tt basic} for the basic bases, {\tt value} for the VA bases, and {\tt smooth} for an additional set intended to remove artificial wiggles from the reddest parts of the XP spectra \citep{RuzMieres2026}}), other two sets are provided, that are optimised for specific purposes. In particular, the ``value added'' (VA) inverse bases are optimised to give the highest fidelity for small-scale spectral features. It is worth checking the effect of the adoption of VA on XPSP in this case of a narrow passband targeting a specific pair of spectral lines. The lower panels of Fig.~\ref{fig:pristine_delta} show indeed that the adoption of VA inverse bases improves the accuracy and, above all, the precision of the CaHK XPSP with respect to the XPSP obtained with basic inverse bases. In particular, the overall $\sigma$ decreases from  $\sigma=0.047$~mag (upper panels of Fig.~\ref{fig:pristine_delta}) to $\sigma=0.034$~mag (lower panels of Fig.~\ref{fig:pristine_delta}). This is the only test we performed with VA inverse bases on narrow band XPSP, 
hence we refrain to draw general firm conclusions. However, given this result as well as those shown in \citet{DR4-DPACP-287}, it is reasonable to recommend the use of VA inverse bases for narrow band XPSP targeting specific spectral features. 
On the other hand, by repeating the analysis shown in Fig.~\ref{fig:sdss_raw} with VA inverse bases, we verified that it makes no perceivable difference in wide band XPSP, with respect to the basic inverse bases case, as expected\footnote{This is strictly true for g,r,i,z band XPSP, while u band XPSP seems to depend on the adopted set of bases, with the basic bases providing higer accuracy. We did not investigate further the effect of the set of inverse bases on the XPSP in the problematic UV passbands.}.

\begin{figure}
\begin{center}
\includegraphics[width=0.8\columnwidth]{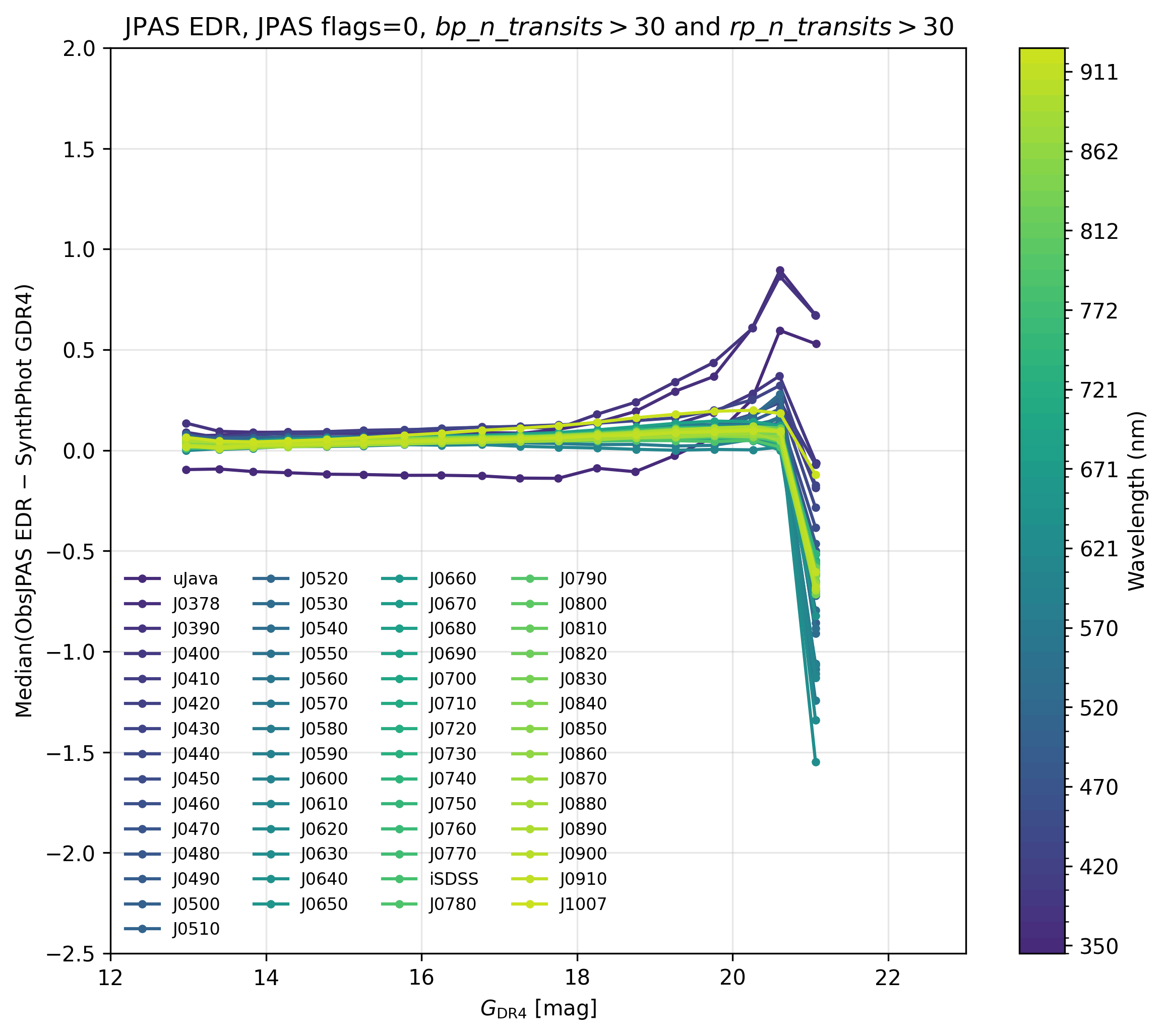}
\includegraphics[width=0.8\columnwidth]{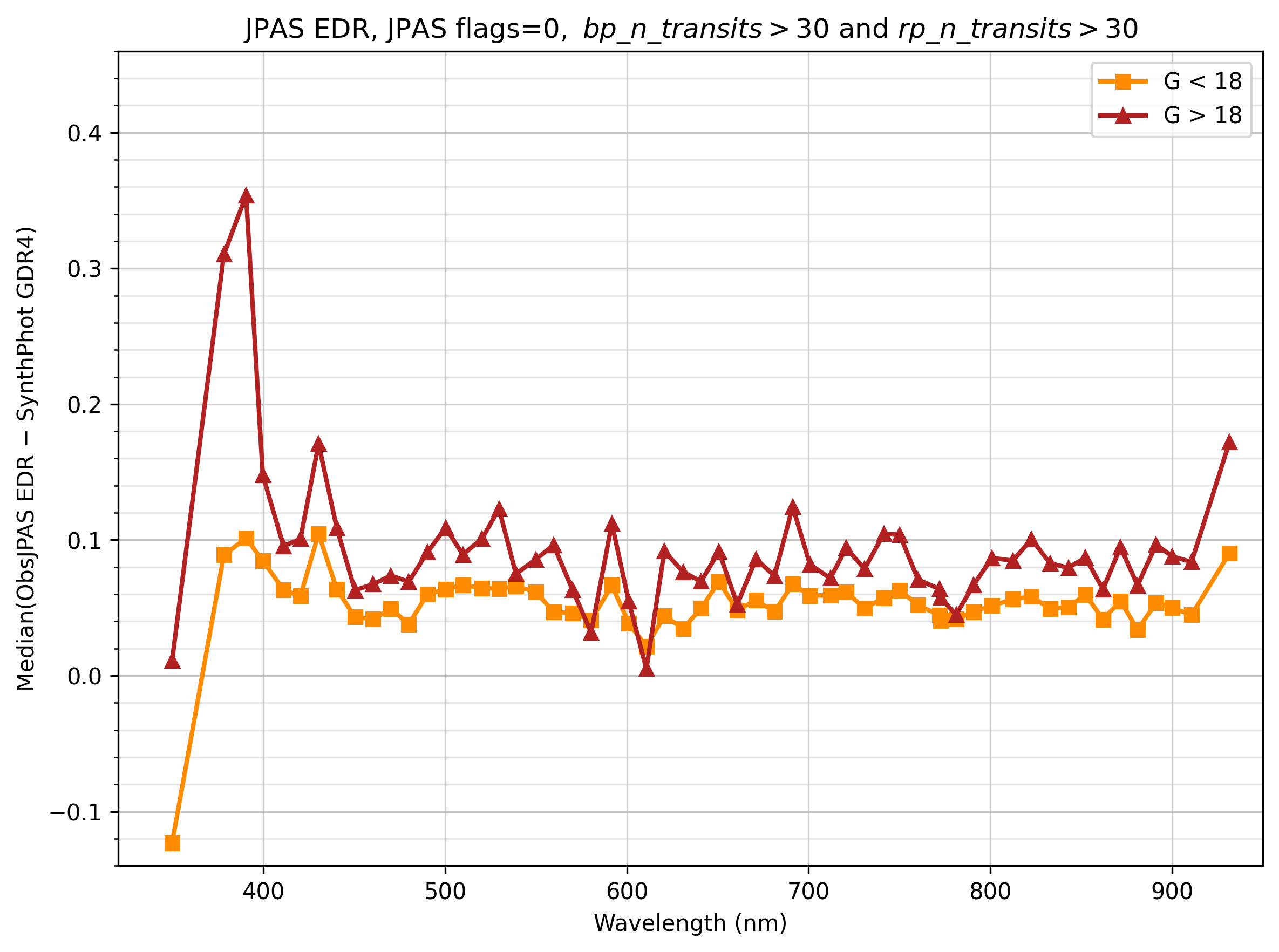}
\caption{Comparison between raw XPSP and reference photometry in the J-PAS passbands for the stars in the J-PAS VS described in Appendix~\ref{sec:app_vs}. Upper panel: median $\rm {\rm \Delta ~mag}$ as a function of $G$ magnitude. The points and the lines are colour-coded according to the central wavelength of the filter. Lower panel: median $\rm {\rm \Delta ~mag}$ as a function of the central wavelength of the filter for stars brighter (orange line and square points) and fainter (orange line and triangular points) than $G=18.0$. Note that the bluest filter, uJava, is a UV filter whose blue edge exceeds the blue limit of the XP response.}
\label{fig:jpas}
\end{center}
\end{figure}

Complementary to the analysis on a very specific individual passband described above, we took advantage of the photometry in 54 medium/narrow (FWHM$\simeq 14$~nm) contiguous filters, plus six wide band filters similar to SDSS ones, provided by the Javalambre Physics of the Accelerating Universe Astrophysical Survey \citep[J-PAS, ][]{JPAS} to test the performance of medium/narrow XPSP over the  large wavelength range covered by the J-PAS system. The results of this test are summarised in Fig.~\ref{fig:jpas}. In the range where the non-linearity effects should be negligible ($G<18.0$) the reference magnitudes are consistently reproduced with a median offset of $\simeq 0.06$~mag over the entire set of filters, with a typical passband-to-passband variation of $\simeq \pm 0.02$~mag. The only magnitude displaying a significantly different median $\rm {\rm \Delta ~mag}$ is for the bluest passband, uJava (FWHM$\simeq 36$~nm), whose blue edge exceeds the blue limit of the XP response, hence cannot be properly derived with XPSP. Comparing the results for $G<18.0$ presented here with those for $G<17.65$ shown in \citet[][see their Fig.~17]{DR3-DPACP-93} it can be appreciated that the large scale trend of $\rm {\rm \Delta ~mag}$ with wavelength across the various filters that was seen in DR3 is virtually disappeared and the local passband-to-passband scatter has been significantly reduced from DR3 to DR4.

\subsection{Summary on raw DR4 XPSP}
\label{sec:summa_raw}

The results presented in this section, together with those shown in \citep{DR4-DPACP-287} demonstrate that the accuracy of DR4 XP spectrophotometry is significantly improved with respect to DR3  \citep[at least for $G>12.0$, see][]{DR4-DPACP-287}. The non-linearity effects have been mitigated in all the explored cases (maximum residual amplitude $\lesssim 5$\% at $G\simeq 20.5$), and the trends with colour, where present, have been also significantly reduced, both on the $\simeq 100$~nm scale sampled by wide filter photometry and on the $\simeq 10-20$~nm scale sampled by narrow/medium filter photometry. Some sizeable discrepancy in the blue side remains, traced by passbands sampling the $390 \lesssim \lambda\lesssim 550$~nm range (SDSS g, PS1 g, JKC B), but is reduced to a maximum amplitude $\lesssim 0.05$~mag\footnote{However it is worth noting that the flux residual of XP spectra with respect to the external reference spectra used for the calibration and validation of the \gaia DR4 IM are remarkably flat within $\ll 1.0$\% of zero in the range 360~nm$\lesssim \lambda \lesssim$600~nm covered by JKC B and SDSS g filters, and within $\le 1.5$\% of zero over the entire XP spectral range, for $G>12.0$ stars \citep[][]{DR4-DPACP-287}. Hence, according to this comparison, XP spectrophotometry and the derived XPSP should be in better agreement with the underlying CALSPEC flux scale than the average ground-base photometry of the RS adopted here. Hence, while we conservatively attribute the trends in $\rm \Delta g$ and $\rm \Delta B$ shown here and in \citep[][]{DR4-DPACP-287} to defects of the \gaia DR4 spectrophotometry in the $\lambda \lesssim$400~nm range, the possibility that defects of the external photometry in these bands are contributing to these trends cannot be excluded.}. The comparisons with narrow/medium filter photometry (Fig.~\ref{fig:jpas} in particular) suggests that these residual issues may be driven by the portion of the XP spectra bluer than $\lambda \simeq 450$~nm. For redder passbands, the residual colour trends are negligible (see Fig.~\ref{fig:ps1_dr3dr4comp_col}, in particular) and only zero point difference $\lesssim 2.0$\% remains, that can be attributed either to the XP flux scale or to the flux scale of the reference photometry, or to a combination of the two. Keeping in mind that the uncertainties on the absolute flux scale are not less than $\simeq 1.0$\% \citep[][and references therein]{Pancino2021}, we can conclude that DR4 spectrophotometry (and, consequently XPSP) shows state-of-the-art accuracy for $\lambda \gtrsim 450$~nm. 

The improvement of the precision of XP spectrophotometry, as traced by XPSP, is evident in the cases where significant room for improvement was available (e.g., SDSS and PS1 g bands). In all the other cases the uncertainty on individual XPSP magnitudes cannot have improved more than what allowed by the increase of the signal-to-noise due to the accumulation of additional data from DR3 to DR4, in any case less than a factor $\sqrt{2}$. We made a simple test for the SDSS and PS1 r and i magnitudes and we found that, for $G\lesssim 17.5$, $\sigma_{DR3}=k\sigma_{DR4}$, with $k$ ranging from $\simeq 1.1$ to $\simeq 1.3$, in line with the expectations.

\section{Standardisation}\label{sec:standa}

There are several approaches that can be attempted to correct the residual imperfections of XP spectrophotometry and XPSP \citep[see, for example][and references therein]{huang_corr,huang26,razim26}. All of them are based on taking an external dataset as a reference for the ``true'' flux scale. Here we do not intend to choose a given reference as the truth for XP spectrophotometry\footnote{Defined as the optimal representation of the intrinsic Spectral Energy Distribution (SED) of the celestial sources.}. Our intent is to transform raw XPSP
into a set of magnitudes that reproduces a given system, as defined by a reference set of photometric standard stars, with the highest fidelity. The main goal is to provide a dense all-sky grid of secondary standard stars for the standardised systems and to allow scientific applications with all-sky photometry in several widely used photometric systems. In some cases this will (presumably) improve the XPSP accuracy also with respect  to the intrinsic spectra of the stars, like e.g in g or B bands, and, in general, it will improve the precision, largely removing the effects of non-linearity and of small residual trends in colour. But it is important to keep in mind that the correction is always toward an external reference whose absolute accuracy is typically not well characterised and uncertain at a level $\gtrsim 1-2$\% \citep[see, e.g.,][and references therein]{Pancino2021, saha26}.

\begin{figure}[h]
\includegraphics[width=\columnwidth]{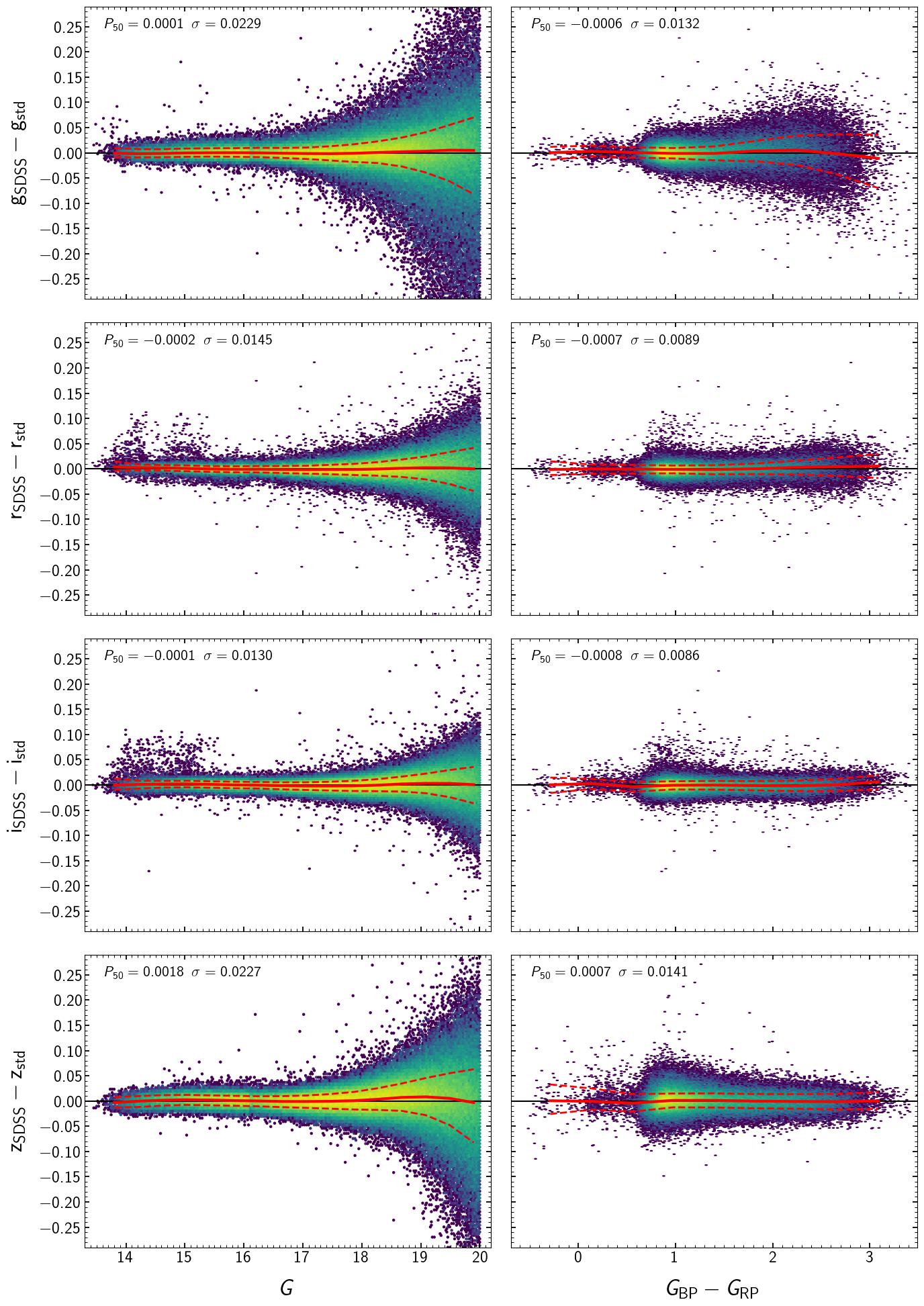}
\caption{Comparison between the standardised XPSP (suffix "std") magnitudes and their corresponding reference magnitudes from the SDSS VS from \citet[][]{Thanjavur2021}, for the g, r, i, and z magnitudes. The arrangement of the figure and the meaning of the symbols are the same as in Fig.~\ref{fig:sdss_raw}.}
\label{fig:sdss_std}
\end{figure}

In DR3 we achieved standardisation by tweaking of the original transmission curves of the various passbands \citep[see][for the rationale behind this choice]{DR3-DPACP-93}. We verified that this method was unable to provide adequate corrections over the wider magnitude range spanned by DR4 spectrophotometry. On the other hand we found that, in most cases, a good standardisations could be achieved by means of low order polynomials in $G$ magnitude and \bprp colour, over the magnitude and colour range covered by the adopted RS.

In Fig.~\ref{fig:sdss_std} we show the same comparison as in Fig.~1 for SDSS g,r,i, and z magnitudes but for standardised XPSP. Standardisation has been achieved by means of polynmials of order $\le 2$ for the r, i, z magnitudes and with two different polynomials of order 4 in two different colour ranges, for the g magnitudes.
The median $\rm {\rm \Delta ~mag}$ is generally within $\pm 3.0$ millimag over the entire magnitude and colour range spanned by data. The precision is also significantly improved, as quantitatively sinthetised by the overall $\sigma$ values, comparing Fig.~\ref{fig:sdss_std} ($0.009\le \sigma \le 0.014$, depending on the passband) with Fig.~\ref{fig:sdss_raw} ($0.011\le \sigma \le 0.029$, depending on the passband).

This is the typical result of the standardisation process whenever it has been applied to wide-band \gaia DR4 XPSP with respect to large and reliable RSs. The magnitudes are reproduced with the accuracy of a few millimag and a precision ranging from 0.5\% to $\lesssim 5.0$\% depending on the magnitude of the star and on the considered passbands (for example, in Fig.~\ref{fig:sdss_std}, at any given $G$ magnitude, the precision is higher in r and i bands than in g and z bands).

A special case is constituted by the standardisation of the F606W and F814W XPSP magnitudes in the Hubble Space telescope (HST) Advanced camera for Surveys (ACS) Wide field Camera (WFC) system (see Appendix~\ref{sec:app_standa}). As discussed in detail in \citet{DR3-DPACP-93} the huge mismatch in field of view and typical dynamic range between HST and \gaia instruments makes it impossible to find a VS for HST photometry comparable to those used for the other standardisations presented here. As far as we searched the literature, the HUGS sample \citep[][see Appendix~\ref{sec:app_vs}]{nardiello18} remains the best choice in terms of magnitude range and number of stars but it is just one possible realisation of the ACS-WFC system, and it contains only $<1000$ stars usable for our purpose. In this case the main goal of standardisation was to provide a uniform all-sky photometric reference system for the most widely used passbands, based on a real state-of-the-art external photometric reference. Standardised XPSP in these passbands allows a user to put actual HST ACS-WFC photometry of different fields and taken at different epochs into a common photometric system by means of in-field secondary standards. This possibility has been exploited, for example, by \citet{mgcs3}  to homogenise their stellar photometry over several sets of ACS-WFC observations. 

Standardised XPSP photometry, when available, as well as the adopted transformations will be accessible via  {\tt GaiaXPy}.
In Appendix~\ref{sec:app_standa} we will show the distributions of $\rm {\rm \Delta ~mag}$ for standardised XPSP analogous to Fig.~\ref{fig:sdss_std} for the PS1, DES-Y6, JKC, HST ACS-WFC, and Pristine systems (see Appendix~\ref{sec:app_vs} for details on the VS and references). It may be worth reporting here than all the standardisations illustrated here and or provided in {\tt GaiaXPy} have been computed and are performed using the XPSP version of the $G$ magnitude and \bprp colour. This has negligible practical effects \citep[see][]{DR4-DPACP-287} but makes the operation of {\tt GaiaXPy} much easier, faster, and simpler. It is clear that general users of the \gaia DR4 data can perform the standardisation of magnitudes in any system for which raw \gaia XPSP can be obtained, following the examples we provide in this paper. From the comparison of raw XPSP with reference photometry from a suitable RS, they can derive transformations mapping raw XPSP obtained with {\tt GayaXPy} into standardised XPSP in that system.

\subsection{Standardisation of UV bands}\label{sec:standa_u}

Ground based UV photometry samples a spectral range that is rich of lines and astrophysical information. Unfortunately, 
photometry in these bands is known to be the most problematic and less precise of the entire optical range \citep[see, e.g.,][and references therein]{Thanjavur2021, Pancino_Landolt, DR3-DPACP-93}. In this context, space-based Gaia XPSP could be of huge help. However, the transmission curves of both SDSS u and JKC U exceed the blue limit of XP spectra, as illustrated in Fig.~\ref{fig:pristine_filter}. The same figure shows that for $\lambda \lesssim 390$~nm the transmission of the BP spectrograph drops to $\lesssim 20$\% and display an irregular shape, hence the sampling of this critical spectral range is sub-optimal also for \gaia spectrophotometry. For these reasons the trends of $\rm {\rm \Delta ~mag}$ as a function of colour are much more complex and of higher amplitude in these UV bands than those observed in $\lambda\gtrsim 400$~nm wide bands. To get a reliable  standardisation for $\rm u_{SDSS}$ and $\rm U_{JKC}$ XP synthetic magnitudes we had to resort to high order polynomials and to limit  the colour range where it can be applied. 
Red stars, say \bprp$\gtrsim 1.4$, have only a tiny fraction of their flux in the range covered by UV bands, hence the signal to noise ratio in that spectral range may be very low also for relatively bright stars, leading to poor XP UV photometry \citep[][]{DR3-DPACP-93}.

\begin{figure}[h]
\includegraphics[width=\columnwidth]{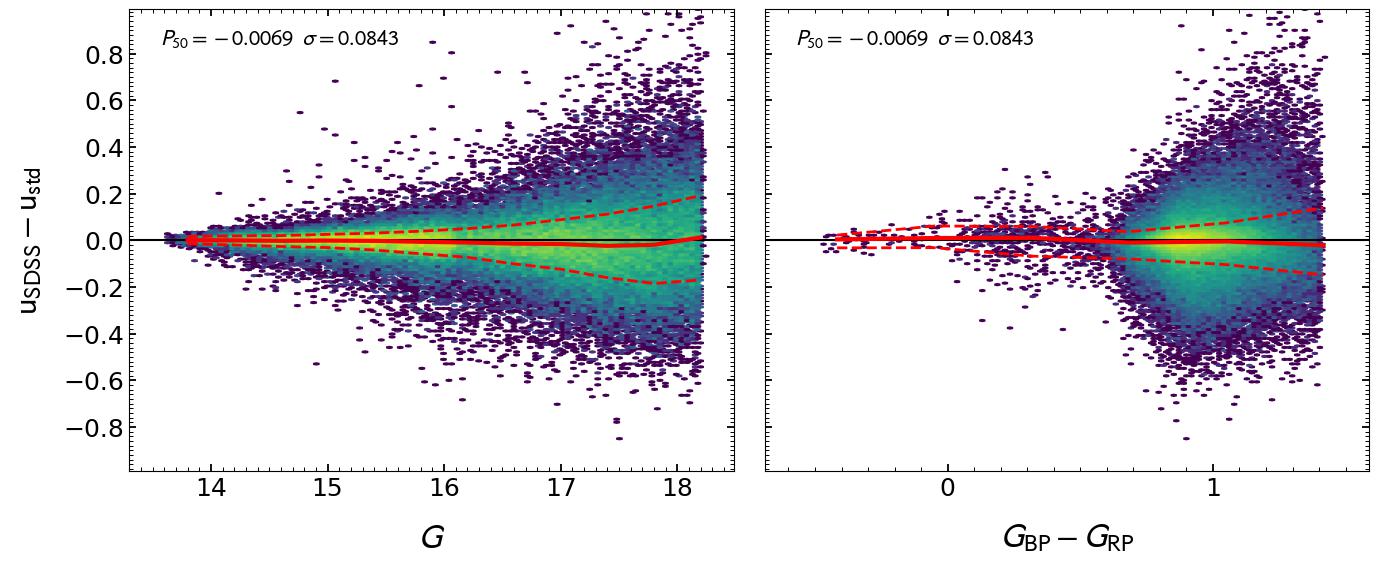}
\includegraphics[width=\columnwidth]{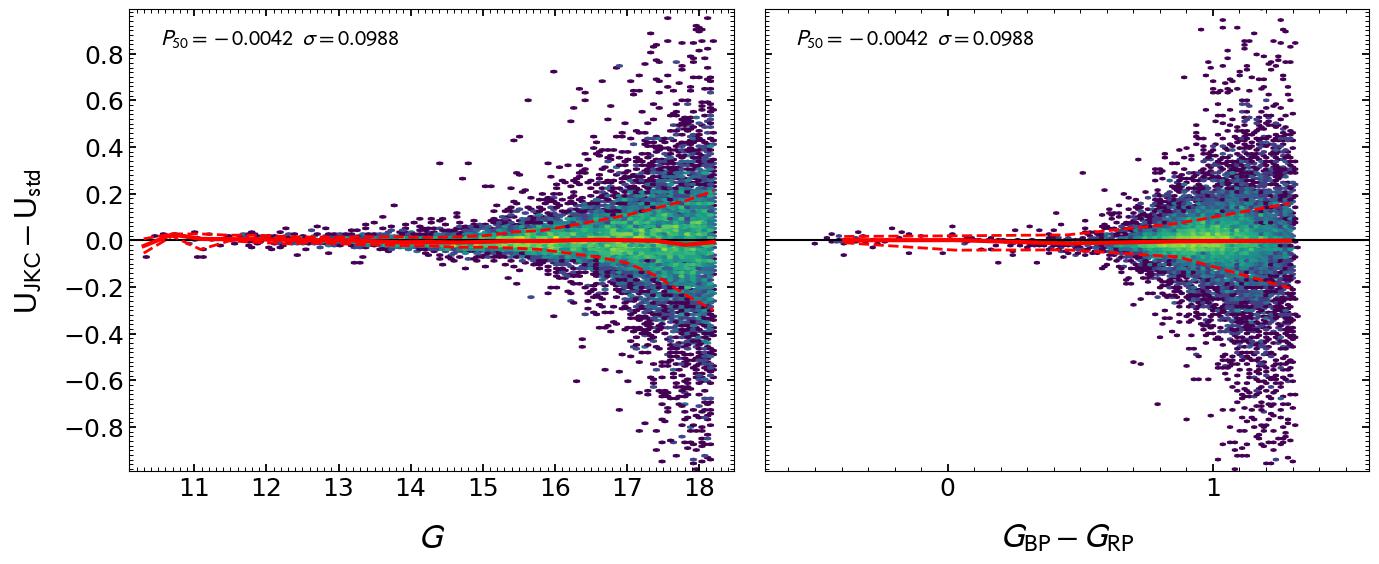}
\caption{Standardisation of UV magnitudes. Upper panel: comparison between the standardised XPSP (suffix "std") SDSS u magnitudes and the corresponding reference u magnitudes from the SDSS VS from \citet[][]{Thanjavur2021}. 
Lower panel: Comparison between the standardised XPSP JKC U magnitudes and the corresponding reference u magnitudes from the Landolt VS from \citet[][see Appendix~\ref{sec:app_vs}]{Pancino_Landolt}.
The arrangement of the figure and the meaning of the symbols are the same as in Fig.~\ref{fig:sdss_raw}.}
\label{fig:sdss_std_u}
\end{figure}


In Fig.~\ref{fig:sdss_std_u} 
we show the distribution of $\rm {\rm \Delta ~mag}$ as a function of $G$ and \bprp for the standardised XPSP $\rm u_{SDSS}$ and $\rm U_{JKC}$, respectively. An overall median accuracy better than 1\% is achieved over the entire magnitude and colour range considered, here limited to \bprp$<1.4$ for $u_{\rm SDSS}$ and to \bprp$<1.3$ for $U_{\rm JKC}$. On the other hand the precision is much worse than that achieved in redder passbands, by a factor approaching 10.
However, in the magnitude range where DR4 and DR3 XPSP overlap, the precision ($\sigma$) has improved by a factor of $\simeq 1.8-2$ from DR3 to DR4, for both $\rm u_{SDSS}$ and $\rm U_{JKC}$.

To have an idea of the role of the RS and of XPSP in the budget of the precision as displayed in Fig.~\ref{fig:sdss_std_u} 
we look at the distribution of errors on individual magnitudes as a function of G, as done in Sect.~\ref{sec:compa}. For $\rm U_{JKC}$ the XPSP errors are smaller than their RS counterparts for G$\lesssim 17.5$ and dominate the precision budget for G$\gtrsim 19.5$. On the other hand, for $\rm u_{SDSS}$ the XPSP errors are larger than their RC counterparts over the entire $G$ range considered. 

\section{Access to \gaia DR4 XPSP and recommendations for users}\label{sec:access}

Both raw and standardised DR4 XPSP can be obtained with {\tt GaiaXPy} in a similar way as for DR3  XPSP\footnote{DR3  XPSP will also remain available.}. In Appendix~\ref{sec:app_gaiaxpy} we provide some examples of Python scripts to get DR4 XPSP with {\tt GaiaXPy}.

There are some general recommendations and suggestions that we would like to list here as a guideline for the users.
In general, both for raw and standardised XPSP:

\begin{itemize}

    \item It is important to remind that XPSP is well defined only for  mean XP spectra of constant point sources, and that the underlying IM is calibrated on stars. XPSP cannot be obtained for epoch spectra and it may be significantly flawed for extended sources and for variable stars of amplitude larger than the photometric uncertainty.

    \item We found that applying the selection {\tt bp\_n\_transits$\ge 30$} and {\tt rp\_n\_transits$\ge 30$} most of the outliers in the distributions of $\rm {\rm \Delta ~mag}$ that we have inspected are effectively removed. We recommend to apply this selection to XPSP retrieved both for calibration and/or scientific purposes.

    \item Selecting XPSP according to the signal-to-noise ratio {\tt flux\_i/flux\_i\_error} or, equivalently, to magnitude uncertainty on individual magnitudes can be an effective way to remove less precise measures from a given dataset, keeping only the most reliable photometry. For the purpose of selecting a reliable sample of secondary standard stars we recommend {\tt flux\_i/flux\_i\_error$>30$} for wide-band magnitudes ({\tt flux\_i/flux\_i\_error$>20$} for wide-band UV magnitudes).

    \item For the purpose of selecting a reliable sample of secondary standard stars additional useful selections can be applied, e.g. pruning out variable stars, extended sources, and or quasars, or selecting the best sources based on other quality parameters, like e.g. {\tt RUWE}, {\tt bprp\_flux\_excess}\footnote{RUWE = Renormalised Unit Weight Error, is a diagnostic of the quality of \gaia astrometric measurements \citep{EDR3-DPACP-128}. For {\tt bprp\_flux\_excess} and the strictly related parameter $C^{*}$ see \citet{Riello2021} and \citet{DR4-DPACP-281}.}, etc. (see Sect.~\ref{sec:gspc}, below).

   \item The XPSP performances have been tested and validated only in the magnitude and colour ranges probed by the adopted VS and illustrated here and in \citet{DR4-DPACP-287}. XPSP of sources with extreme colours and magnitudes must be considered with caution. When XPSP is retrieved with {\tt GaiaXPy} each flux and or magnitude is associated to a flag indicating if the star has \bprp and $G$ values enclosed within the validated range or not. 
    
\end{itemize}

In particular, for standardised photometry:

\begin{itemize}

    \item Standardisations are valid only in the range of magnitudes and colours in which the transformations have been obtained. Extrapolating the predictions of polynomials  beyond this range can lead to significantly erroneous corrections. For this reason {\tt GaiaXPy} provides standardised magnitudes only for stars whose \bprp and $G$ values are enclosed within the validity range of the standardising transformations.
    
    \item In many cases, this choice imposes relatively severe limits to the brightest standardised magnitude that can be achieved, due to the limits in the magnitude range of the adopted RS. For instance, no DR4 standardised XPSP in the SDSS system can be obtained for stars having $G\le 13.6$. We address the users interested in the bright regime not covered by DR4 standardised XPSP to DR3 standardised XPSP that is not expected to suffer this kind of extrapolation effects, due to the different way in which it has been derived \citep[with the exception of UV magnitudes;][]{DR3-DPACP-93}.
    
\end{itemize}

\subsection{The \gaia DR4 Synthetic Photometry Catalogue }
\label{sec:gspc}

As discussed in Sect.~\ref{sec:intro}, one of the most important applications of \gaia XPSP is to provide dense all-sky grids of secondary photometric standard stars in any system with passbands included in the XP spectral range. This is especially true for standardised photometry, since \gaia-DR4 XPSP allows one to have secondary standard stars in any area of the sky to get photometric calibration with in-field standards in many widely used photometric systems.

To facilitate the process of photometric calibration with in-field DR4 XPSP standards, in analogy with what we have done in DR3 \citep{DR3-DPACP-93}, we provide a catalogue accessible from the \gaia archive, including standardised photometry in the SDSS ugriz bands, JKC UBVRI bands and in the HST  ACS-WFC F606W and F814W bands, together with the associated uncertainties, the \gaia DR4 Synthetic Photometry Catalogue (GSPC-DR4; DR4 archive table {\tt dr4.synthetic\_photometry\_gspc}).


We included in the GSPC-DR4 only sources:

\begin{itemize}
    
    \item having {\tt bp\_n\_transits$\ge 30$} and {\tt rp\_n\_transits$\ge 30$}
    
    \item having valid $G$, $G_{BP}$, and $G_{RP}$ magnitudes  
    
    \item that are not flagged as variable stars or non single stars\footnote{Due to the need to generate the catalogue at a time when the final products on variability and non single stars were not available yet, our selection was based on a preliminary version. Users are encouraged to double-check their selection querying the final \gaia-DR4 tables from the archive. See \url{https://www.cosmos.esa.int/web/gaia/dr4-known-issues\#SynthPhotPossibleContamination} for additional details.}
    
    \item have $\rm 0.85\le RUWE\le 1.15$ and {\tt ipdFracMultiPeak}$\le  2$
    
    \item have $|C^*|<3.0\sigma$
    
\end{itemize}

For each source, we included in the catalogue a given magnitude only if the signal-to-noise ratio is {\tt flux\_i/flux\_i\_error$>30$} for wide-band magnitudes ({\tt flux\_i/flux\_i\_error$>20$} for wide-band UV magnitudes).
For each flux/magnitude included in the GSPC-DR4 the flag indicating if the star lies in the $G$ and \bprp range where the standardisation in the considered band can be applied or not is provided ({\tt mag\_flag}). While it may appear redundant, this flag  tells if a given magnitude has been excluded from the catalogue because the standardisation was not applicable or because of a signal-to-noise ratio below the threshold. 

\begin{table}[htbp]
\caption{Content of the GSPC-DR4.}
\label{tab:n_gspc}
\centering
\begin{tabular}{l r c c}
\hline\hline
\noalign{\smallskip}
Passband  & N$_{\star}$ & $G$ range & \bprp range \\
\noalign{\smallskip}
\hline
\noalign{\smallskip}
$U_{\mathrm{JKC}}$                  &  37,212,069 & [10.0,18.8]& [-0.5,1.15]$^{\dagger}$ \\
$B_{\mathrm{JKC}}$                  & 238,526,848 & [10.0,18.8] & [+0.5,2.8]$^{\dagger}$ \\
$V_{\mathrm{JKC}}$                  & 301,750,527 & [10.0,18.8]& [-0.5,2.8] \\
$R_{\mathrm{JKC}}$                  & 301,766,572 & [10.0,18.8]& [-0.5,2.8] \\
$I_{\mathrm{JKC}}$                  & 301,766,208 & [10.0,18.8]& [-0.5,2.8] \\
$u_{\mathrm{SDSS}}$                 &  35,597,056 & [13.6,18.2]& [-0.5,1.4] \\
$g_{\mathrm{SDSS}}$                 & 359,379,062 & [13.6,20.0]& [-0.5,3.2] \\
$r_{\mathrm{SDSS}}$                 & 493,211,560 & [13.6,20.0]& [-0.5,3.2] \\
$i_{\mathrm{SDSS}}$                 & 546,299,866 & [13.6,20.0]& [-0.5,3.2] \\
$z_{\mathrm{SDSS}}$                 & 432,628,161 & [13.6,20.0]& [-0.5,3.2] \\
F606W & 294,449,840 & [11.0,19.0]& [-0.1,2.0] \\
F814W & 294,448,992 & [11.0,19.0] &[-0.1,2.0] \\
\noalign{\smallskip}
\hline
\end{tabular}
\tablefoot{$^{\dagger}$ Due to an error in the catalogue production phase, the colour range of the magnitudes included 
in the GSPC-DR4 is restricted to $G_{BP}-G_{RP}<1.15$ instead of $G_{BP}-G_{RP}<1.15$ for $U_{\mathrm{JKC}}$ and to
$G_{BP}-G_{RP}>+0.5$ instead of $G_{BP}-G_{RP}>-0.5$ for $B_{\mathrm{JKC}}$. Standardised magnitudes over the full range can 
obtained with GaiaXPy.
F606W and F814W magnitudes are in the ACS/WFC system.}
\end{table}

The number of individual magnitudes included in the GSPC-DR4
is reported in Table~\ref{tab:n_gspc}, together with the $G$ magnitude and the \bprp colour ranges for which they are provided. In spite of the fact that in the DR3 version of the GSPC there was no colour limit and no bright magnitude limit, the number of sources included in GSPC-DR4 is significantly higher in all the considered passbands, except the UV ones. Considering the passband with the largest number of entries in both catalogues, $i_{\mathrm{SDSS}}$: the GSPC-DR3 included magnitudes for 218,890,040 stars, 194,853,547 of which in the validated range of colour and magnitude, while the GSPC-DR4 includes 546,299,866 stars lying in the validated colour and magnitude range. In particular, we stress again that for $G>17.65$ the GSPC-DR3 included only an handful of local white dwarf stars, while the GSPC-DR4 samples stars of virtually any spectral type down to a magnitude limit ranging from G=18.2 to G=20.0, depending on the considered passband.

Unfortunately, for a problem occurred in the production phases, the JKC B magnitudes and fluxes of all the stars having \bprp$<+0.5$ are missing in the GSPC-DR4\footnote{See \url{https://www.cosmos.esa.int/web/gaia/dr4-known-issues\#SynthPhotCompleteness} for further details.}. To overcome this issue, we provide in a Zenodo repository\footnote{\url{ https://zenodo.org/record/tbd} real link to be provided on publication} a complete catalogue of standardised XPSP JKC photometry. In the same repository, catalogues of standardised XPSP photometry in the PS1 system (grizy bands) and DES-Y6 system (grizY bands) are also provided, with exactly the same selections applied to the GSPC-DR4, as well as the tables with the values of $P_{16}$, $P_{50}$, $P_{84}$ as a function of \bprp colour and $G$ magnitude shown as red curves in all the plots analogous to Fig.~\ref{fig:sdss_raw} presented in this paper.

\section{Summary and perspectives} \label{sec:summa}

In this paper we have presented a useful by-product of \gaia-DR4 spectrophotometry, that is the synthetic photometry that can be obtained for 1.8 billion of stars with XP spectra included in the \gaia archive \citep{DR4-DPACP-297,DR4-DPACP-282}, in any passband included in the XP wavelength range.
The accuracy and precision of raw XPSP has been evaluated by comparison with large and reliable external photometry (VS), showing that both properties were significantly improved from \gaia-DR3 to \gaia-DR4. The improvements in the accuracy and precision and the huge increase in the number of stars for which XPSP is made available in \gaia-DR4 (that is, in the density of potential secondary standard stars in any optical system) imply that a significant step has been indeed made toward the goal of the \gaia-based re-foundation of optical photometry envisaged in \citet{DR3-DPACP-93}.

\begin{figure}[h]
\begin{center}
\includegraphics[width=0.95\columnwidth]{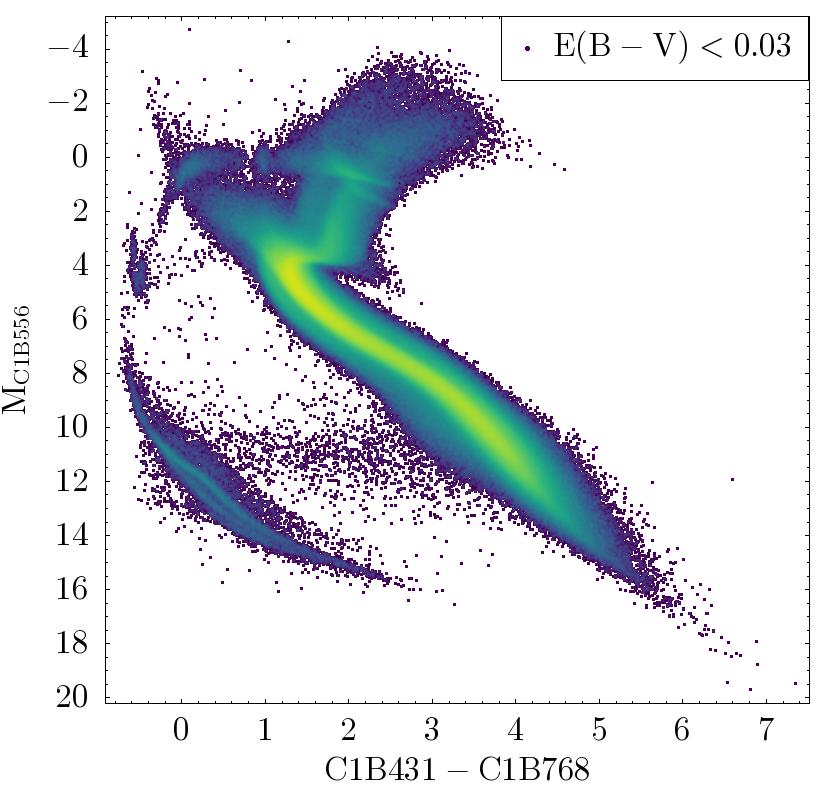}
\caption{Distance-corrected colour - magnitude diagram of a sample of high latitude ($|b|>40.0$), low-extinction ($E(B-V)<0.03)$ stars with {\tt parallax/parallax\_error$>10$}. The adopted raw XP synthetic magnitudes are from the original \gaia system \citep{Jordi2006}.}
\label{fig:c1_hrd}
\end{center}
\end{figure}

\begin{figure}[h]
\includegraphics[width=\columnwidth]{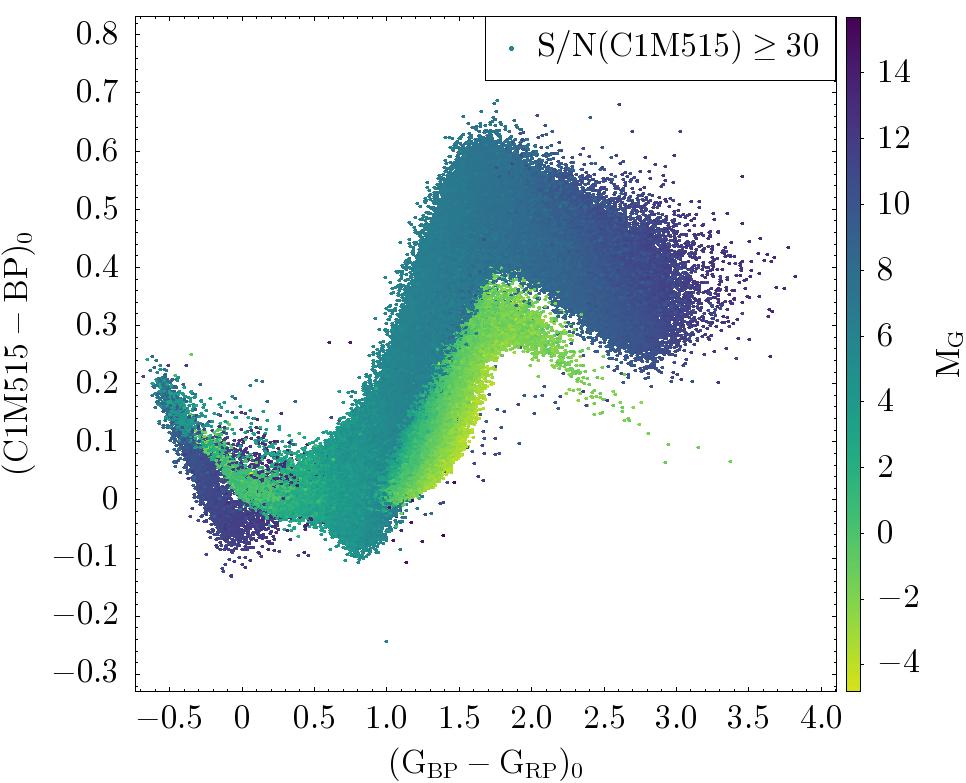}
\caption{Colour-colour diagram including the medium-band stellar gravity-sensitive magnitude in the C1M515 filter from the set of the original \gaia system \citep{Jordi2006}. The sample comprises high latitude ($|b|>40.0$) with {\tt parallax/parallax\_error$>10$}. Points are colour coded according to their absolute $G$ magnitude, highlighting the power of the diagnostic plot in discriminating dwarf  ($M_G\gtrsim 4.0$) from giant stars ($M_G\lesssim 0.0$) for $(G_{BP}-G_{RP})_0\ge 1.2$.}
\label{fig:c1_colcol}
\end{figure}

For several widely-used photometric systems we provide also the possibility to get the standardised version of XPSP. With the process of standardisation, XPSP magnitudes are lead to reproduce with the highest fidelity existing photometric systems, to the median accuracy of few millimag and  precision typically ranging from $\sigma\lesssim 0.01$~mag to $\sigma\lesssim 0.05$~mag, depending on the magnitude of the stars.
In this way, rich all-sky samples of secondary standard stars in these systems can be easily obtained.

To ease the use of standardised XPSP photometry we provide it also in the form of a ready-to-use catalogue accessible from the \gaia archive, the GSPC-DR4.
The GSPC-DR4 contains standardised photometry in the JKC, SDSS and HST ACS/WFC systems for up to $\simeq 500$ million selected stars. Catalogues analog to the GSPC-DR4 are provided also for the PS1 and DES-Y6 photometric systems and are available in the Zenodo repository$^14$.

XPSP offers many options to extract astrophysical information from XP spectra, e.g. by combining photometry from different systems, from narrow-medium and wide-band photometry, by designing one's own photometric system best-suited for a given scientific purpose, etc. As a simple illustration of this kind of possibilities we show in Fig.~\ref{fig:c1_hrd} and Fig.~\ref{fig:c1_colcol} two diagrams obtained with XPSP photometry in the C1 system, that was originally devised for the \gaia mission but it was not implemented in the actual instruments on board of the spacecraft \citep{Jordi2006}, as it was replaced by BP and RP spectrophotometers. The adopted sample is a set of high latitude ($|b|>40.0$) stars having high precision parallaxes from \gaia DR4 ({\tt parallax/parallax\_error$>10$}) and low photometric uncertainties in the G, $\rm G_{BP}$, and $\rm G_{RP}$ magnitudes ($\le 0.033$~mag).

From the distance-corrected colour - magnitude diagram shown in Fig.~\ref{fig:c1_hrd} it can be appreciated the incredible level of detail that is revealed by this combination of filters, like. e.g., the striking bimodality of the red giant branch \citep[][]{DR2-DPACP-31},
the crossing around $M_{C1B556}\simeq 0.0$ and $C1B431-C1B768=1.8$ between the sequence of red clump stars, nearly horizontal, and that of the red giant branch bump, rising in luminosity from red (metal-rich stars) to blue (metal-poor stars) colours \citep{sc_rgb,sc_book}, the thin diagonal signature of the asymptotic giant branch clump around  $M_{C1B556}\simeq 1.0$, and the peculiar morphology of the extreme horizontal branch population at \bprp$<0.0$ and $M_{C1B556}\simeq 4.0$ \citep{sc_rgb,sc_book}, just limiting us to the brightest part of the diagram.
Figure~\ref{fig:c1_colcol}, on the other hand, displays the sensitivity to stellar surface gravity of the C1M515 medium-width filter (FWHM$\simeq 18.0$~nm) targeting the Mg triplet at 518~nm \citep[see][for additional details and reference on this technique to discriminate between dwarf and giant stars]{nb515}.

\begin{figure}[h]
\includegraphics[width=\columnwidth]{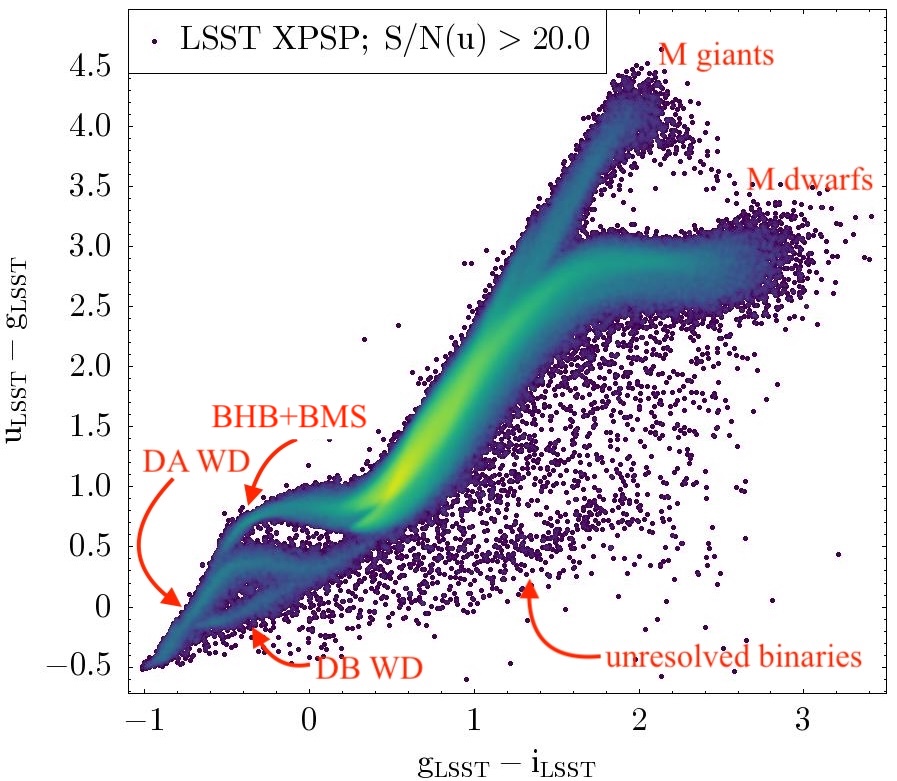}
\caption{u-g vs g-i colour-colour diagram of a sample of high latitude ($|b|>40.0$), low-extinction ($E(B-V)<0.03)$ stars with {\tt parallax/parallax\_error$>10$}, in the LSST system. The loci of some spectral type are labelled: WD DA= DA type White Dwarfs, WD DA= DA type White Dwarfs, BHB = Blue Horizontal Branch stars, BMS = Blue Main Sequence stars.}
\label{fig:LSST_colcol}
\end{figure}

Another important application is exploring the behaviour of a photometric system not yet deployed or just deployed, or in a range of magnitudes where the data are missing. For example, in Fig.~\ref{fig:LSST_colcol} we show a beautiful colour-colour diagram using XPSP magnitudes in the system of the Legacy Survey of Space and Time \citep[LSST,][]{lsst}\footnote{\url{https://rubinobservatory.org/explore/how-rubin-works/lsst}}, which began operations only on June 30, 2026 \citep[see][for a DR3 application of this kind]{bellaz24}. Moreover, magnitudes in any desired system can be obtained for any desired set of stars having XP spectra  in the \gaia archive, e.g., to derive useful transformations. In \citet{DR4-DPACP-277}, for example, XPSP was used to obtain transformations between LSST magnitudes and \gaia magnitudes, and between James Webb Space Telescope (JWST) magnitues and \gaia magnitudes, best suited for RR~Lyrae variable stars, to allow to homogeneously populate light curves with epoch photometry coming from all the three sources (\gaia, LSST and JWST).

It may be also worth noting that XPSP may be a unique tool to put photometry from different sources into a common flux scale. Imagine, for example, that to reconstruct the SED of a distant galaxy or the light curve of a SNe one has to merge photometry obtained with different instruments and different photometric systems. Calibrating each set of observations with in-field secondary standards from \gaia raw XPSP will achieve the goal, since all raw XPSP is funded on the same XP flux scale and comes from the same observational material. 

Finally, it may be useful to keep in mind that comparison of raw XPSP with theoretical predictions from stellar evolution models would remove any uncertainty related to the non-perfect knowledge of the actual transmission curve of the observed magnitudes. XPSP and theoretical models can use exactly the same transmission curve to measure and predict photometry in a given band. This curve does not come from a laboratory measurement on a physical optical element (filter), but it is a data table and, consequently, it is perfectly known.

While we are writing this \gaia DR4 paper, the operations in view of DR5 have already started and are ongoing. The process of internal and external calibration of \gaia spectrophotometry is being continuously improved, by adding new dependencies, exploring new approaches, using additional datasets for calibration and validation. We are confident that the quality of spectrophotometry, including XPSP, will consequently improve. In spite of the remarkable results obtained till now, the best is likely yet to come.


\begin{acknowledgements}

This work presents results from the European Space Agency (ESA) space mission {\it Gaia}. {\it Gaia} data are being processed by the {\it Gaia} Data Processing and Analysis Consortium (DPAC). Funding for the DPAC is provided by national institutions, in particular the institutions participating in the {\it Gaia} Multilateral Agreement (MLA). The {\it Gaia} mission website is \url{https://www.cosmos.esa.int/gaia}. The {\it Gaia} archive website is \url{https://archives.esac.esa.int/gaia}. The detailed list of acknowledgements for the {\it Gaia} mission and data processing can be found in \citet{DR4-DPACP-297} and at \url{https://gea.esac.esa.int/archive/documentation/GDR4/Miscellaneous/sec_acknowl}. Instructions for how to acknowledge the use of {\it Gaia} data are given at \url{https://www.cosmos.esa.int/web/gaia-users/credits}.
Additional acknowledgments are given in Appendix \ref{sec:app_ack}.
\end{acknowledgements}


\bibliographystyle{aa} 
\bibliography{refs,dpac,dr4-papers} 


\begin{appendix} 
\nolinenumbers



\section{Additional plots on standardised XPSP photometry}
\label{sec:app_standa}

\begin{figure}[h]
\includegraphics[width=\columnwidth]{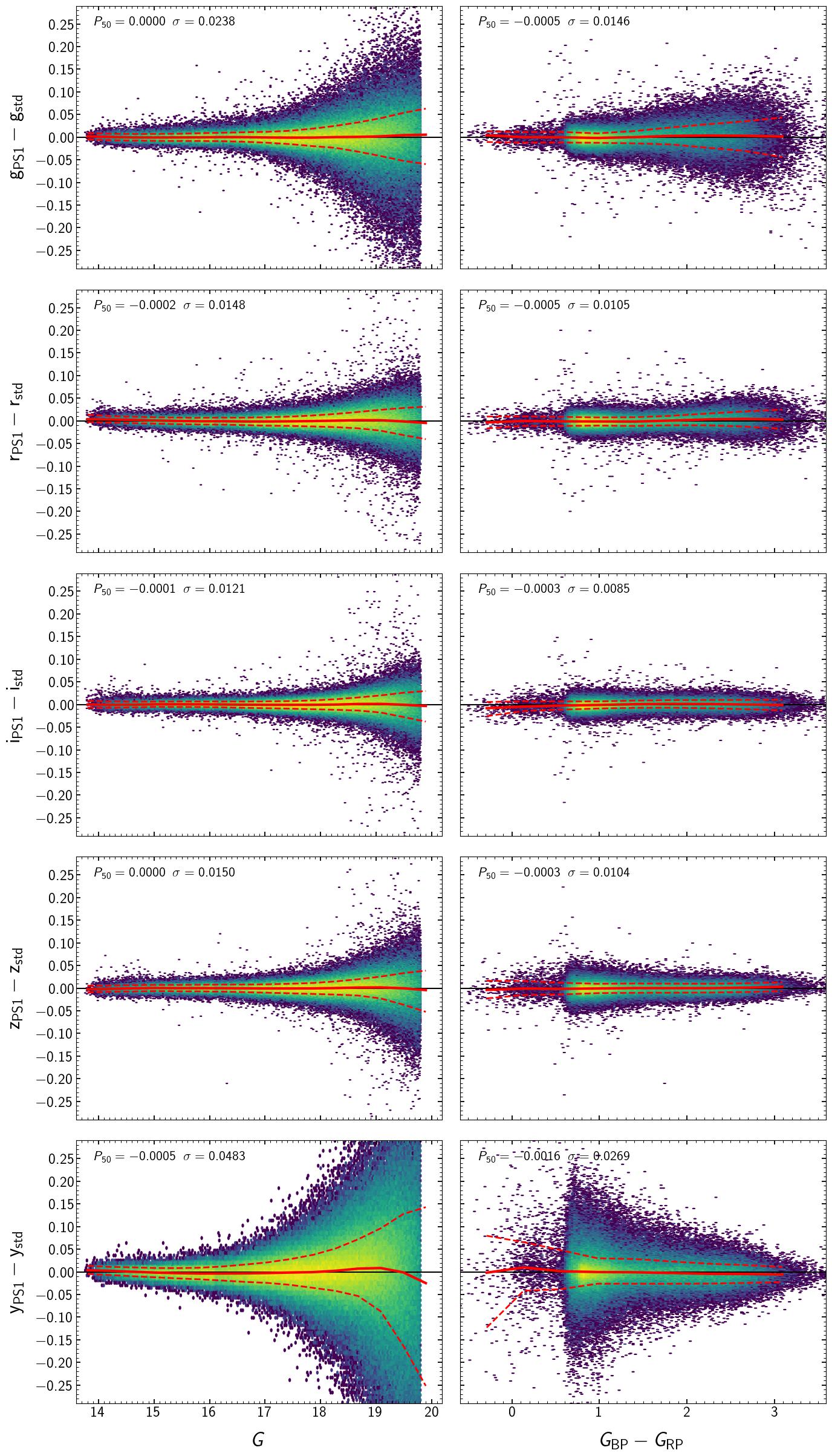}
\caption{Comparison between the standardised XPSP (suffix "std") magnitudes and their corresponding reference magnitudes from the PS1 VS  (see Appendix~\ref{sec:app_vs}) for the g, r, i, z, and y magnitudes. }
\label{fig:ps1_std}
\end{figure}

\begin{figure}[h]
\includegraphics[width=\columnwidth]{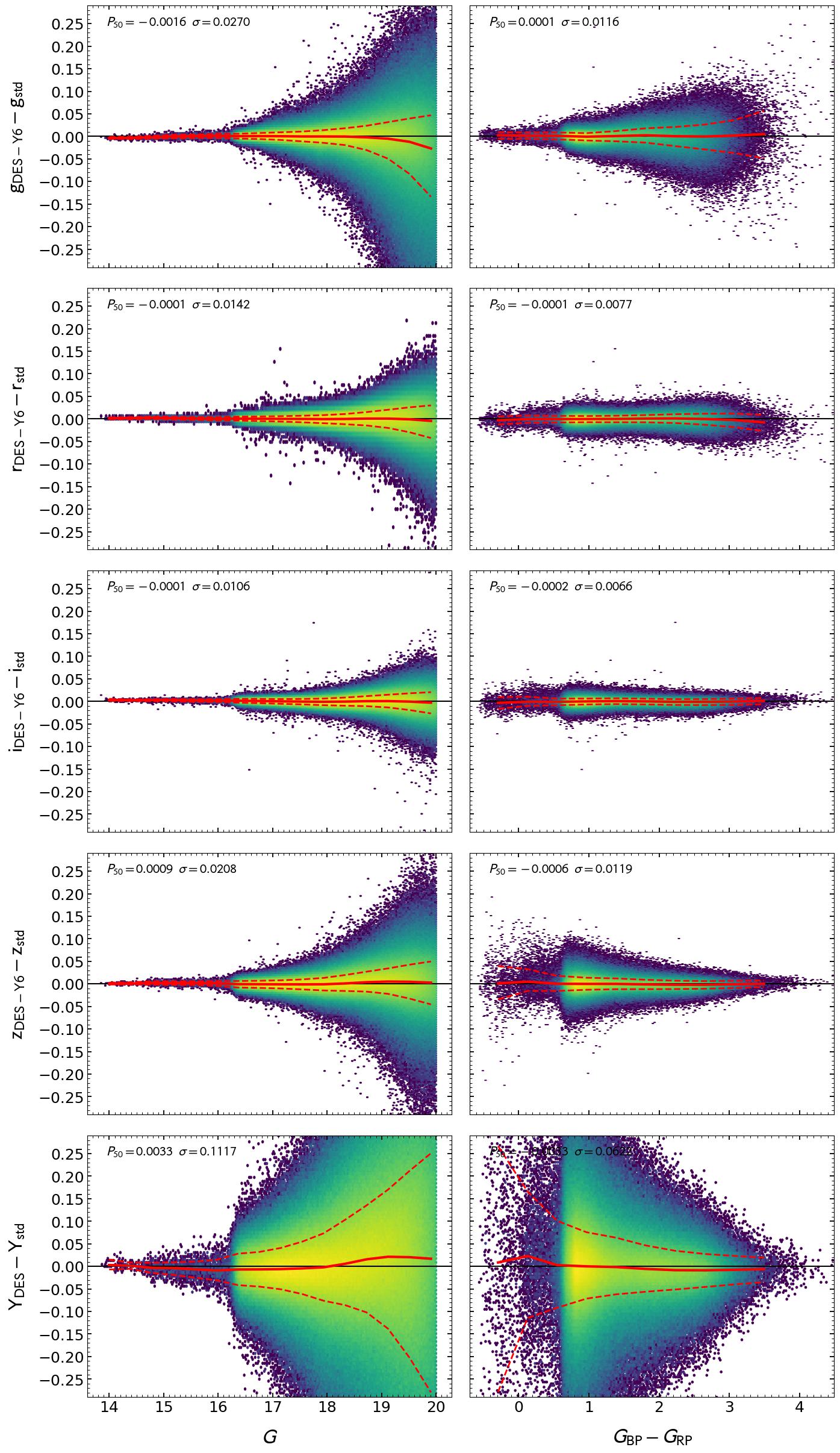}
\caption{Comparison between the standardised XPSP (suffix "std") magnitudes and their corresponding reference magnitudes from the DES-Y6 VS  (see Appendix~\ref{sec:app_vs}) for the g, r, i, z, and Y magnitudes. }
\label{fig:des_std}
\end{figure}

\begin{figure}[h]
\includegraphics[width=\columnwidth]{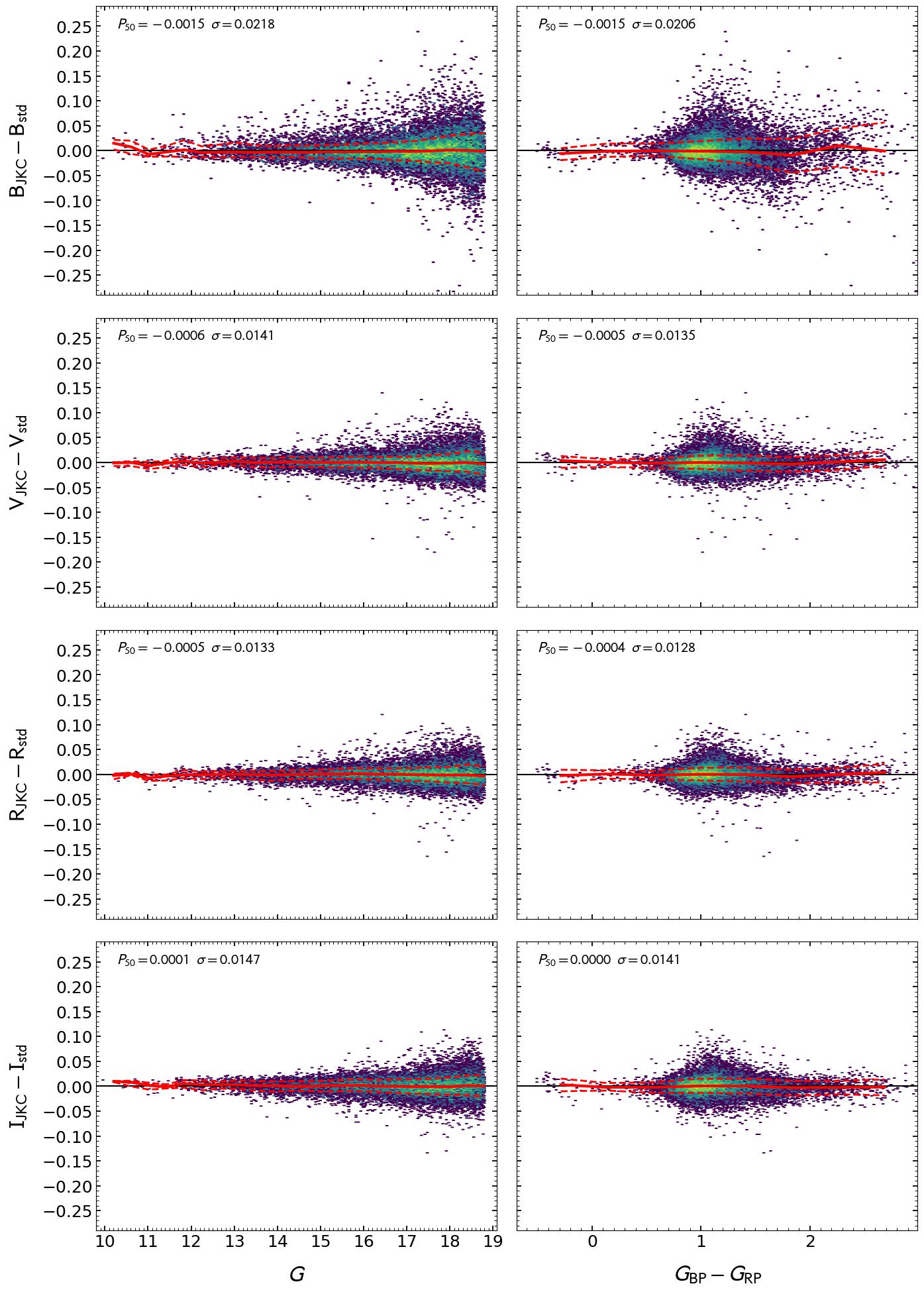}
\caption{Comparison between the standardised XPSP (suffix "std") magnitudes and their corresponding reference magnitudes from the Landolt VS  (see Appendix~\ref{sec:app_vs}) for the JKC B, V, R, and I magnitudes. }
\label{fig:jkc_std}
\end{figure}

\begin{figure}[h]
\includegraphics[width=\columnwidth]{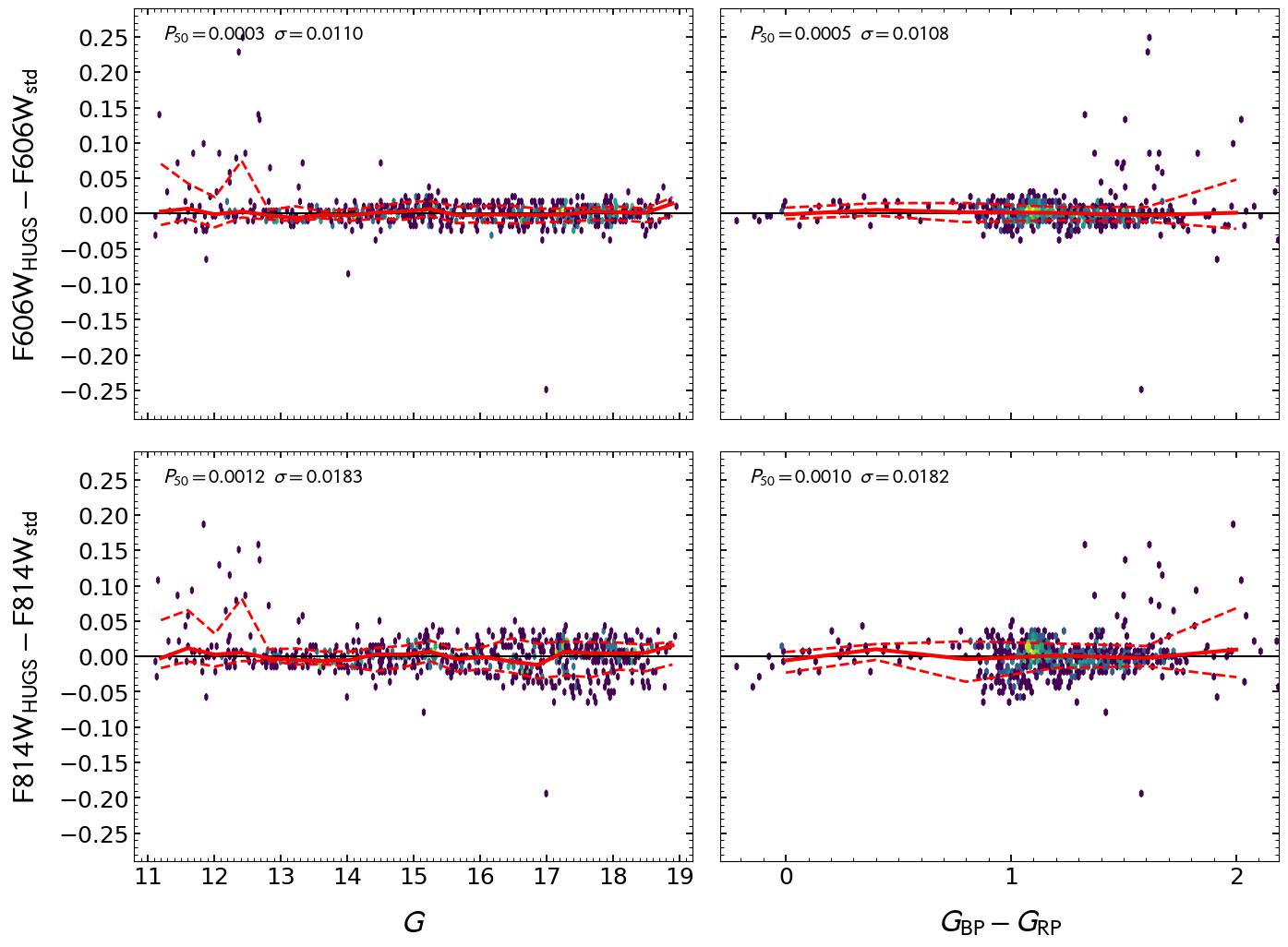}
\caption{Comparison between the standardised XPSP (suffix "std") F606W and F814W magnitudes and their corresponding reference magnitudes from the HST/ACS-WFC VS  (see Appendix~\ref{sec:app_vs}). }
\label{fig:hst_std}
\end{figure}

\begin{figure}[h]
\includegraphics[width=\columnwidth]{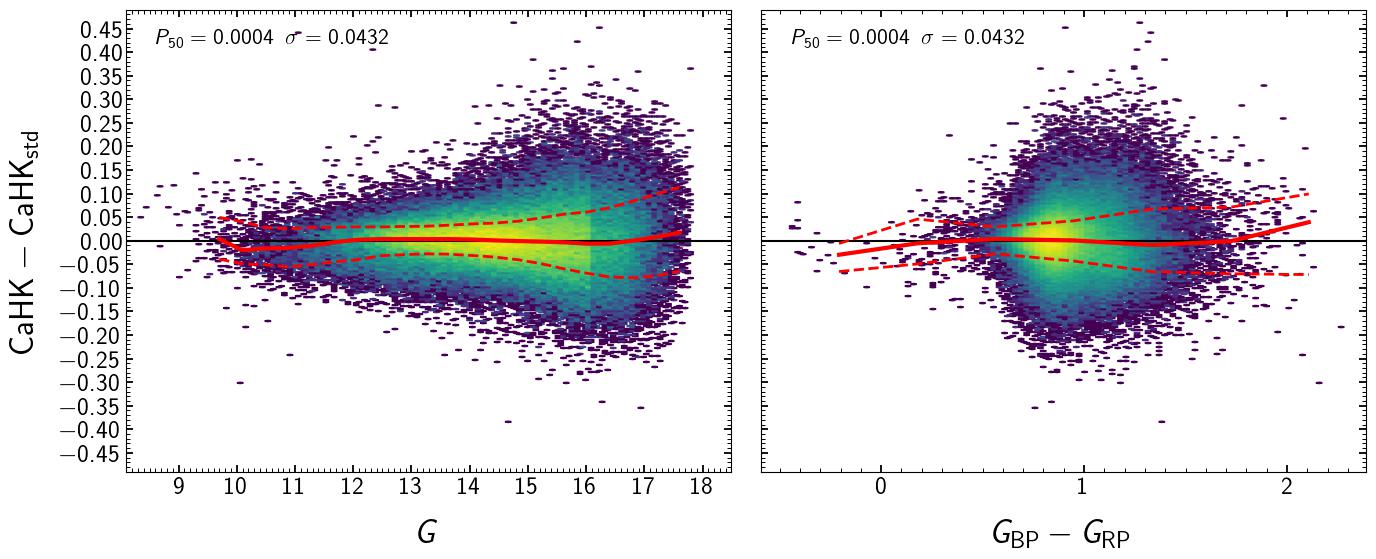}
\includegraphics[width=\columnwidth]{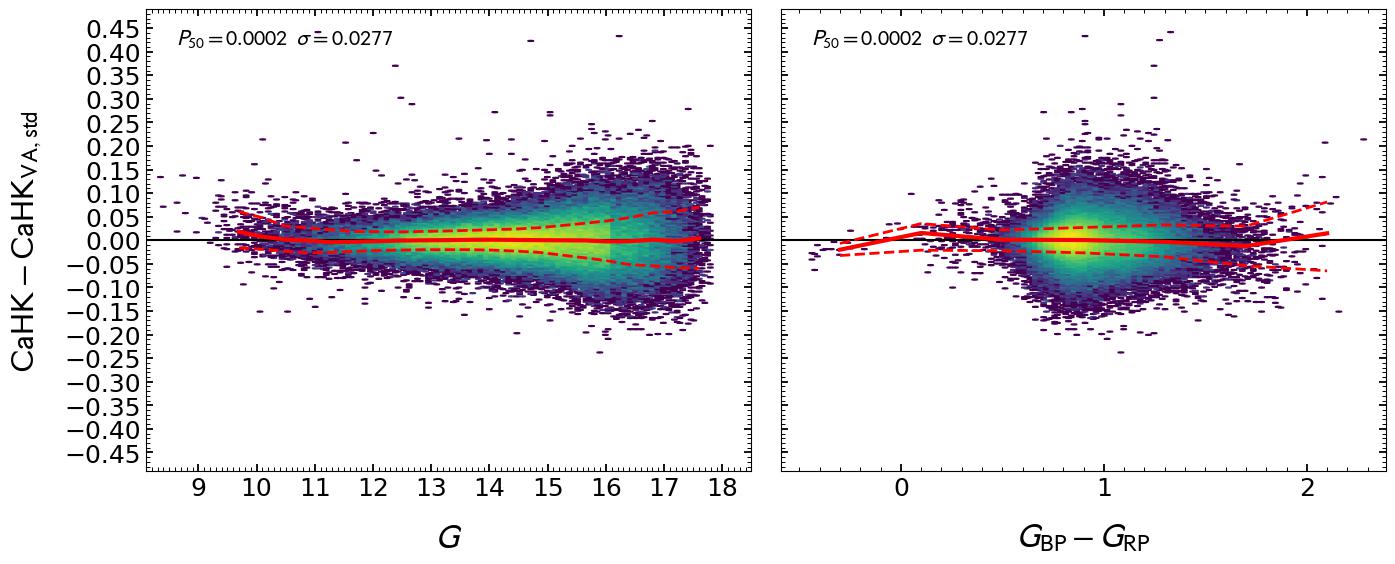}
\caption{Comparison between the standardised XPSP (suffix "std") Pristine CaHK magnitude and its corresponding reference magnitude from the Pristine VS  (see Appendix~\ref{sec:app_vs}). Upper panel: XPSP photometry obtained with basic basis functions. Lower panel: XPSP photometry obtained with VA basis functions.}
\label{fig:pristine_std}
\end{figure}

In this Appendix we show the distribution of $\rm {\rm \Delta ~mag}$ as a function of $G$ magnitude and \bprp colour for standardised XPSP in the PS1 system (Fig.~\ref{fig:ps1_std}), the DES system, as defined by the DES-Y6 VS (Fig.~\ref{fig:des_std}), the JKC system (Fig.~\ref{fig:jkc_std}; for the U band see Fig.~\ref{fig:sdss_std_u}), for the HST ACS-WFC F606W and F814W magnitudes (Fig.~\ref{fig:hst_std}), for the Pristine CaHK passband (Fig.~\ref{fig:pristine_std}; the validity range of this standardisation is $-0.5<$\bprp$<2.0$  and $9.0<G<18.0$).
The arrangement of the figures and the meaning of the symbols are the same as in Fig.~\ref{fig:sdss_raw}. We recall that in the left column of panels the $\rm {\rm \Delta ~mag}$ is plotted as a function of $G$ magnitude for the entire VS, while in the right column  is plotted as a function of $G_{BP}-G_{RP}$ colour only for stars brighter than $G=18.5$.

In Table~\ref{tab:n_ssc} we summarise the content of the 
all-sky catalogues of standardised magnitudes in the PS1 and DES-Y6 systems described in Sect.~\ref{sec:gspc}, that we make publicly available in the dedicated Zenodo repository${14}$. The structure of the table is the same as Table~\ref{tab:n_gspc}.

\begin{table}[htbp]
\caption{Content of the catalogues of standardised secondary standard stars in the PS1 and DES-Y6 systems. {\bf to be updated before publication}}
\label{tab:n_ssc}
\centering
\begin{tabular}{l c c c}
\hline\hline
\noalign{\smallskip}
Passband  & N$_{\star}$ & $G$ range & \bprp range \\
\noalign{\smallskip}
\hline
\noalign{\smallskip}
$g_{\mathrm{PS1}}$     & 330,156,252 & [13.7,19.8]& [-0.5,3.5] \\
$r_{\mathrm{PS1}}$     & 439,654,351 & [13.7,19.8]& [-0.5,3.5] \\
$i_{\mathrm{PS1}}$     & 453,650,571 & [13.7,19.8]& [-0.5,3.5] \\
$z_{\mathrm{PS1}}$     & 431,801,448 & [13.7,19.8]& [-0.5,3.5] \\
$y_{\mathrm{PS1}}$     & 144,014,850 & [13.7,19.8]& [-0.5,3.5] \\
$g_{\mathrm{DES-Y6}}$  & 331,931,480 & [13.9,20.0]& [-0.5,3.5] \\
$r_{\mathrm{DES-Y6}}$  & 454,756,680 & [13.9,20.0]& [-0.5,3.5] \\
$i_{\mathrm{DES-Y6}}$  & 491,425,841 & [13.9,20.0]& [-0.5,3.5] \\
$z_{\mathrm{DES-Y6}}$  & 335,876,899 & [13.9,20.0]& [-0.5,3.5] \\
$Y_{\mathrm{DES-Y6}}$  & 59,063,963 & [13.9,20.0]& [-0.5,3.5] \\
\noalign{\smallskip}
\hline
\end{tabular}
\tablefoot{Catalogues available at \url{https://zenodo.org/record/tbd}. Same selections as in the GSPC-DR4}
\end{table}



\FloatBarrier

\section{Comparing ${\rm \Delta ~mag}$ trends with $G$ magnitude}
\label{sec:app_nonlin}

\begin{figure}[h]
\includegraphics[width=\columnwidth]{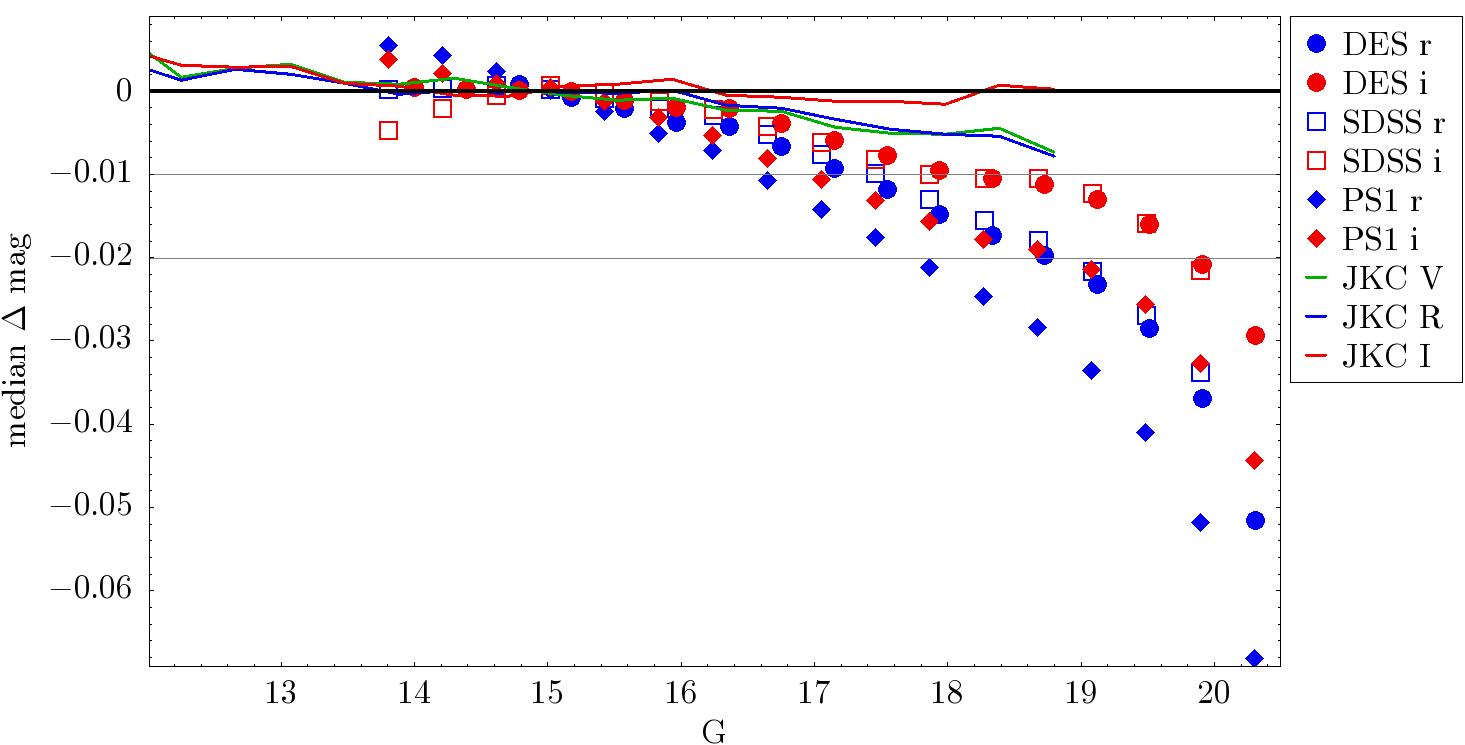}
\caption{Comparison between the median ${\rm \Delta ~mag}$ as a function of $G$ magnitude for raw XPSP in the r and i bands for the SDSS, PS1 and DES systems and in the V,R, and I bands for the JKC systems. To remove the effects of tiny zero point differences we normalised all the curves to ${\rm \Delta ~mag}=0.0$ in the range $14.5<G<15.5$.}
\label{fig:nonlin}
\end{figure}

To provide a more detailed insight into the non-linearity shown by XP spectrophotometry as traced by XPSP we compare, in Fig.~\ref{fig:nonlin}, the trends of median ${\rm \Delta ~mag}$ as a function of $G$ magnitude for different passbands in different photometric systems, as traced by the comparison of \gaia DR4 XPSP with the reference magnitudes from the adopted VS (see Sect.~\ref{sec:compa}, Sect.~\ref{sec:app_vs}, and \citealt{DR4-DPACP-287}). To avoid any sigificant impact of colour trends on the magnitude trends we are interested in, we selected passbands showing negligible ${\rm \Delta ~mag}$ trends with colour, in particular the r and i bands for the SDSS, PS1 and DES systems, and the V, R, and I bands for the JKC system. Due to the magnitude limits of the adopted VS, the trends in the SDSS, PS1 and DES systems are traced only for $G>13.6$, while the trends in the JKC system are traced only down to $G\le 18.8$. To make the comparison between trends more straightforward, we removed any tiny difference in the zero points by shifting all the curves to have mean $\langle {\rm \Delta ~mag}\rangle =0.0$ in the range $14.5<G<15.5$.

The amplitude of the trends varies from system to system (or, equivalently, in this context, from VS to VS),
with the largest(smallest) amplitude observed in the comparison with PS1(JKC), and  from passbands to passbands, with lower amplitudes in i bands than in r bands, and in I band than in V and R bands. The former effect may suggest that the reference flux scale may also play a role in these trends, the latter that the amplitude of the non-linearity depends on the considered region of XP spectra.

On the other hand, the overall shape of the median trends
displayed in Fig.~\ref{fig:nonlin} is similar. From the normalisation region ($G\simeq 15.0$) to $G\simeq 18.5$ there is an almost-linear branch going from ${\rm \Delta ~mag}=0.0$ to $|{\rm \Delta ~mag}|=0.01-0.02$ in 3.5 magnitudes, while at fainter magnitudes there is a kind of exponential branch going from $|{\rm \Delta ~mag}|=0.01-0.02$ to $|{\rm \Delta ~mag}|=0.03-0.07$ in 2.0 magnitudes.
This faint and steeper branch is akin to the "hockey stick effect" discussed in \citet{DR3-DPACP-93}.
This conclusions have been confirmed by many other tests and comparison performed during the process leading to DR4 and not shown here for obvious reasons of space.

We do not know the origin of these trends, that are empirically corrected in standardised XPSP assuming that the photometry in the adopted RS is perfectly linear. It may be worth noting that the significant mitigation of their amplitude from DR3 to DR4 (see Sect.~\ref{sec:compa}) has been achieved by means of a refinement in the production of mean XP spectra \citep[internal calibration; ][]{DR4-DPACP-282}. On this basis, it may be supposed that the residual non-linearity observed in XP spectrophotometry may be due to some subtleties of the internal calibration process. We hope that the changes in this process that are being planned for DR5 can further mitigate or remove these trends in the final \gaia data release.

\FloatBarrier

\section{Validating and reference samples}
\label{sec:app_vs}

In this section we describe the VS used in this paper. In all the cases in which we performed a standardisation, the VS was used also as RS, that is the set of standard stars defining the photometric system that we intended to reproduce. Several of the VS adopted here are based on those we used in \citet{DR3-DPACP-93}. When possible, an extended version of them has been adopted, allowing us to compare XPSP and external photometry down to the fainter magnitude limits reached in \gaia DR4. When not otherwise stated, we limited our comparison to \gaia DR4 primary sources having {\tt bp\_n\_transits$\ge 30$} and {\tt rp\_n\_transits$\ge 30$}, since we verified that these selections are very effective in removing from the samples the vast majority of strong photometric outliers. The selection criteria applied to the external catalogues to produce the final VS are various and may depend on different factors, like, for example, the properties of the catalogue (e.g., the selections already performed by the authors, its content in terms of number of sources and quality parameters available), or the epoch when the selection was performed, dictated by the schedule of workflow for \gaia DR4, such that, e.g., in some cases, quality selections are performed on \gaia DR3 parameters. The key point is that in all cases we did our best to include only bona-fide well-measured stars covering large ranges in colour and magnitude in the final VS and this should be sufficient to ensure the reliability of our validation and standardisation process, that can be judged by the results shown in Sect.~\ref{sec:compa}, Sect.~\ref{sec:standa}, and Appendix~\ref{sec:app_standa}.

\begin{itemize}

\item{} SDSS VS. From the same set of SDSS photometric standard stars used in \citet{DR3-DPACP-93}, that is \citet{Thanjavur2021}, we selected all the stars having more than six SDSS observations in each band ($N_j>6$, where j=u,g,r,i,z), satisfying the following conditions on photometric uncertainties: $e_{\rm u}<0.3$,  $e_{\rm g}<0.03$, $e_{\rm r}<0.01$, $e_{\rm i}<0.02$, and  $e_{\rm z}<0.05$, and having a valid estimate of the extinction $A_{\rm r}$ included in the \citet{Thanjavur2021} catalogue. Then we matched the resulting sample by position with {\tt gaiadr3\_gaia.source}, adopting a tolerance of $0.5\arcsec$  and limiting to sources with $G<21.0$, $RUWE<1.3$ and {\tt VarFlag} not equal to 'VARIABLE'. We end up with a final VS containing 389,179 stars that we used for the g,r,i and z SDSS magnitudes. For SDSS u band we used a subsample keeping only stars with $\rm 5.0<u_{XPSP}<22.0$ and $e_{\rm u,XPSP}<0.2$ (131,942 sources).

\item{} PS1 VS. Starting from the same chunks of PS1 photometry \citep{Magnier2020} that we used in \citet{DR3-DPACP-93} we selected all the sources having more than six PS1 observations in each band ({\tt j\_chp\_psf\_nphot}$>6$, where j=g,r,i,z,y), morphology parameters indicating stellar nature in the g and r passbands (g\_chp\_psf\-g\_chp\_kron$>-0.3$, g\_chp\_psf-g\_chp\_kron $<0.1$,  r\_chp\_psf\-r\_chp\_kron$>-0.3$, r\_chp\_psf-r\_chp\_kron $<0.1$ and $|{\tt stargal}|\le 1.0$), and satisfying the following conditions on photometric uncertainties: $e{\rm _g}<0.03$, $e_{\rm r}<0.03$, $e_{\rm i}<0.03$, and  $e_{\rm z}<0.05$, $e_{\rm y}<0.05$. Then we matched the resulting sample by position with {\tt gaiadr3\_gaia.source}, adopting a tolerance of $0.5\arcsec$  and limiting to sources with $RUWE<1.3$ and {\tt VarFlag} not equal to 'VARIABLE'. The final VS sample contains 342,218 sources.

\item{} JKC VS. We used the curated collection of Landolt's standard stars provided by \citet{Pancino_Landolt}, that is a revised and updated version of the sample we used in \citet{DR3-DPACP-93}. 
We selected the stars flagged as best-quality by \citet{Pancino_Landolt}, e.g., having {\tt qual}$=0$ and {\tt GaiaEDR3}$>0$. After matching with {\tt gaiadr4\_gaia.source} we also required $RUWE<1.3$. The final VS for the V,B,R, and I bands includes 23,523 stars. For the U band we additionally selected the stars having $\rm 5.0<U_{\rm XPSP}<22.0$ and $e_{\rm U,XPSP}<0.1$ ( 10,582 stars).

\item{} HST/ACS-WFC VS. We used the catalogue selected  in \citet{DR3-DPACP-93} from the HUGS dataset \citep{nardiello18}, applying the following additional selections based on DR4 data: {\tt bp\_n\_transits$\ge 10$} and {\tt rp\_n\_transits$\ge 10$}, $RUWE<1.3$ and $|C^*|<0.05$. The final VS contains only 723 stars. 

\item{} DES VS. The DES-Y6 set of photometric standard stars in the g, r, i, z and Y bands provided by \citet{DESY6} has been adopted.
We selected according to the number of measures and to the photometric uncertainties as follows: {\tt NGOOD\_G}$>5$, {\tt NGOOD\_R}$>5$, {\tt NGOOD\_I}$>5$, {\tt NGOOD\_Z}$>1$, and {\tt NGOOD\_Y}$>1$; $e_g<0.02$, $e_r<0.02$, $e_i<0.02$, and  $e_z<0.04$, $e_Y<0.04$. Then we matched the resulting sample by position with {\tt gaiadr3\_gaia.source}, adopting a tolerance of $0.5\arcsec$  and limiting to sources with $G<21.0$, $RUWE<1.3$,  {\tt VarFlag} not equal to 'VARIABLE', and having $C^*$ within $1\sigma$ of the distribution, given the $G$ magnitude, following \citep{Riello2021}.
The final VS includes 3,218,942 sources.

\item{} J-PAS VS. We extracted the VS from the J-PAS early data release\footnote{\href{https://www.j-pas.org/datareleases/jpas_early_data_release}{https://www.j-pas.org/datareleases/jpas\_early\_data\_release}} (J-PAS EDR). J-PAS EDR (released in November 2024 and based on images collected from May 2023 to May 2024 by the JST250 telescope with the JPCam camera) provides scientific data in 54 narrow-band filters, 2 intermediate-band filters and the iSDSS band covering an effective area of $\sim 17$ square degrees. Among the 799\ 780
 sources in the catalogue we used 30\ 067 primary sources in \gdr{4}, not having saturation or other flag issues in J-PAS and having more than 30 transits in each BP and RP instruments.

\item{} Pristine VS. We extracted the VS from the Pristine DR2 catalogue\footnote{\url{https://zenodo.org/records/19465499}} \citep{pristine_dr2}. We selected stars according to Pristine parameters, {\tt merged\_CASU\_flag}$=-1$ (bona fide stars), ${\tt Pvar}<0.3$ and ${\tt d_{CaHK}}<0.01$, and to \gaia DR3 parameters included in the Pristine catalogue, $RUWE<1.4$ and $|C^{\star}|<0.1$, following the advice of members of the Pristine team. 
The final VS contains 175704 sources.



\end{itemize}


\section{Retrieving \gaia DR4 XPSP with {\tt GaiaXPy}: examples}\label{sec:app_gaiaxpy}

GaiaXPy provides the \texttt{generate} function to compute synthetic photometry directly from Gaia XP continuous spectra. Synthetic photometry can be generated both in the original photometric systems (raw XPSP) and, where available, in their standardised counterparts.

In GaiaXPy releases supporting \gaia-DR4, photometric system names are prefixed by the Gaia data release to which they apply, e.g.\ \texttt{DR3\_} and \texttt{DR4\_}.

The photometric systems available in the installed version of GaiaXPy can be inspected using \texttt{get\_available\_systems()}:

\begin{lstlisting}[language=Python,
numbers=left, xleftmargin=3em, framexleftmargin=2em]
from gaiaxpy import PhotometricSystem
PhotometricSystem.get_available_systems()
\end{lstlisting}

For example, synthetic photometry in the Johnson-Kron-Cousins (JKC) system can be generated from a file containing XP continuous mean spectra as follows:

\begin{lstlisting}[language=Python,
numbers=left, xleftmargin=3em, framexleftmargin=2em]
from gaiaxpy import generate, PhotometricSystem

input_file = 'xp_continuous_mean_spectra.csv'
ps = PhotometricSystem.DR4_JKC

xpsp = generate(input_file, photometric_system=ps, save_file=False)

\end{lstlisting}

The returned \texttt{pandas.DataFrame} (\texttt{xpsp} in the example) contains the synthetic photometry
for the passbands of the selected photometric system.

When a standardised version of the system is available, standardised
XPSP can be obtained by selecting the corresponding standardised
photometric system:

\begin{lstlisting}[language=Python,
numbers=left, xleftmargin=3em, framexleftmargin=2em]
from gaiaxpy import generate, PhotometricSystem

input_file = 'xp_continuous_mean_spectra.csv'
ps = PhotometricSystem.DR4_JKC_Std

xpsp_std = generate(input_file, photometric_system=ps, save_file=False)
\end{lstlisting}

Several photometric systems can also be generated in a single call:

\begin{lstlisting}[language=Python,
numbers=left, xleftmargin=3em, framexleftmargin=2em]
systems = [
    PhotometricSystem.DR4_JKC,
    PhotometricSystem.DR4_JKC_Std,
    PhotometricSystem.DR4_SDSS_Std
]

xpsp = generate(input_file, photometric_system=systems, save_file=False)
\end{lstlisting}

The input to \texttt{generate} does not need to be a file; GaiaXPy also accepts other input types, including a \texttt{pandas.DataFrame}, an ADQL query, or a list of Gaia source identifiers.

A number of optional arguments provide additional control over the generation of the synthetic photometry. In particular, \texttt{truncation=True} enables coefficient truncation, \texttt{input\_correction} controls the application of corrections to the input XP spectra, and \texttt{error\_correction=True} enables the correction of the estimated photometric uncertainties. Columns from the input catalogue can be propagated to the output using \texttt{additional\_columns}. For a complete description of the available options and their usage, refer to the package documentation and \citet{RuzMieres2026,DR4-DPACP-282}.

By default, the generated synthetic photometry can also be written to disk. The output location, file name, and format can be specified using \texttt{output\_path}, \texttt{output\_file}, and \texttt{output\_format}, respectively. Setting \texttt{save\_file=False}, as in the examples above, returns the result without creating an output file.

\section{Acknowledgements}
\label{sec:app_ack}

The authors of this paper acknowledge the financial support to this project by:

\begin{itemize}
\item the Agenzia Spaziale Italiana (ASI) through contracts I/037/08/0, I/058/10/0, 2014-025-R.0, 2014-025-R.1.2015, and 2018-24-HH.0, its addendum 2018-24-HH.1-2022 and 2025-10-HH.O to the Italian Istituto Nazionale di Astrofisica (INAF), contract 2014-049-R.0/1/2, 2022-14-HH.0 to INAF for the Space Science Data Centre (SSDC, formerly known as the ASI Science Data Center, ASDC);

\item  the United Kingdom Particle Physics and Astronomy Research Council (PPARC), the United Kingdom Science and Technology Facilities Council (STFC), and the United Kingdom Space Agency (UKSA) through the following grants to the University of Bristol, Brunel University London, the Open University, the University of Cambridge, the University of Edinburgh, the University of Leicester, the Mullard Space Sciences Laboratory of University College London, and the United Kingdom Rutherford Appleton Laboratory (RAL): PP/D006503/1, PP/D006511/1, PP/D006546/1, PP/D006570/1, PP/D006791/1, ST/I000852/1, ST/J005045/1, ST/K00056X/1, ST/K000209/1, ST/K000756/1, ST/K000578/1, ST/L002388/1, ST/L006553/1, ST/L006561/1, ST/N000595/1, ST/N000641/1, ST/N000978/1, ST/N001117/1, ST/S000089/1, ST/S000976/1, ST/S000984/1, ST/S001123/1, ST/S001948/1, ST/S001980/1, ST/S002103/1, ST/V000969/1, ST/W002469/1, ST/W002493/1, ST/W002671/1, ST/W002809/1, EP/V520342/1, ST/X00158X/1, ST/X001601/1, ST/X001636/1, ST/X001687/1, ST/X002667/1, ST/X002683/1, ST/X002969/1 and ST/Z000459/.

\item This work used IRIS computing resources funded by the Science and Technology Facilities Council (UK).

\item R.A.\ thanks the German Space Agency DLR for support (grants 50QG1403, 50QG2102, and 50QG2605) and gratefully acknowledges the financial support provided by the German Federal Ministry of Research, Technology and Space (BMFTR) in the framework of the Knowledge creates perspectives for the region!, for the project StStG – DZA – Aufbauphase: Deutsches Zentrum f\"ur Astrophysik, Gro\ss{}forschungszentrum in der s\"achsischen Lausitz: Aufbauphase 2026, grant number 03WSP1746.

\item JMC and CJ were (partially) supported by the Spanish MICIN/AEI/10.13039/501100011033 and by "ERDF A way of making Europe" and «Next Generation EU»/PRTR, by the European Union through grant PID2021-122842OB-C21, PID2024-157964OB-C21, PID2021-125451NA-I00 and CNS2022-135232 and PID2024-160244NB-100 and PPCC2023 the Institute of Cosmos Sciences University of Barcelona (ICCUB, Unidad de Excelencia Mar\'{\i}a de Maeztu) through grant CEX2024-001451-M and the project 2021-SGR-00679 GRC de l'Agència de Gestió d'Ajuts Universitaris i de Recerca (Generalitat de Catalunya). This work was supported by activities carried out under a programme of, and funded by, the European Space Agency (EXPRO 4000132226 and PRODEX 4000145062).

\item E.P. acknowledges the co-funding by the European Union (ERC-2022-AdG, {\em "StarDance: the non-canonical evolution of stars in clusters"}, Grant Agreement 101093572, PI: E. Pancino).

\end{itemize}

The \gaia\ project and data processing have made use of:
\begin{itemize}
\item the Set of Identifications, Measurements, and Bibliography for Astronomical Data \citep[SIMBAD,][]{2000AAS..143....9W}, the `Aladin sky atlas' \citep{2000A&AS..143...33B,2014ASPC..485..277B}, and the VizieR catalogue access tool \citep{2000A&AS..143...23O}, all operated at the Centre de Donn\'{e}es astronomiques de Strasbourg (\href{http://cds.u-strasbg.fr/}{CDS});
\item the National Aeronautics and Space Administration (NASA) Astrophysics Data System (\href{http://adsabs.harvard.edu/abstract_service.html}{ADS});

\item the software products \href{http://www.starlink.ac.uk/topcat/}{TOPCAT}, \item Astropy, a community-developed core Python package for Astronomy \citep{2018AJ....156..123A};
\item  NumPy \citep{harris2020array};

\item the first data release of the Pan-STARRS survey \citep{panstarrs1,panstarrs1b,panstarrs1c,panstarrs1d,panstarrs1e,panstarrs1f}. The Pan-STARRS1 Surveys (PS1) and the PS1 public science archive have been made possible through contributions by the Institute for Astronomy, the University of Hawaii, the Pan-STARRS Project Office, the Max-Planck Society and its participating institutes, the Max Planck Institute for Astronomy, Heidelberg and the Max Planck Institute for Extraterrestrial Physics, Garching, The Johns Hopkins University, Durham University, the University of Edinburgh, the Queen's University Belfast, the Harvard-Smithsonian Center for Astrophysics, the Las Cumbres Observatory Global Telescope Network Incorporated, the National Central University of Taiwan, the Space Telescope Science Institute, the National Aeronautics and Space Administration (NASA) through grant NNX08AR22G issued through the Planetary Science Division of the NASA Science Mission Directorate, the National Science Foundation through grant AST-1238877, the University of Maryland, Eotvos Lorand University (ELTE), the Los Alamos National Laboratory, and the Gordon and Betty Moore Foundation;

\item the thirteenth release of the Sloan Digital Sky Survey \citep[SDSS DR13,][]{2017ApJS..233...25A}. Funding for SDSS-IV has been provided by the Alfred P. Sloan Foundation, the United States Department of Energy Office of Science, and the Participating Institutions. SDSS-IV acknowledges support and resources from the Center for High-Performance Computing at the University of Utah. The SDSS web site is \url{https://www.sdss.org/}. SDSS-IV is managed by the Astrophysical Research Consortium for the Participating Institutions of the SDSS Collaboration including the Brazilian Participation Group, the Carnegie Institution for Science, Carnegie Mellon University, the Chilean Participation Group, the French Participation Group, Harvard-Smithsonian Center for Astrophysics, Instituto de Astrof\'isica de Canarias, The Johns Hopkins University, Kavli Institute for the Physics and Mathematics of the Universe (IPMU) / University of Tokyo, the Korean Participation Group, Lawrence Berkeley National Laboratory, Leibniz Institut f\"ur Astrophysik Potsdam (AIP),  Max-Planck-Institut f\"ur Astronomie (MPIA Heidelberg), Max-Planck-Institut f\"ur Astrophysik (MPA Garching), Max-Planck-Institut f\"ur Extraterrestrische Physik (MPE), National Astronomical Observatories of China, New Mexico State University, New York University, University of Notre Dame, Observat\'ario Nacional / MCTI, The Ohio State University, Pennsylvania State University, Shanghai Astronomical Observatory, United Kingdom Participation Group, Universidad Nacional Aut\'onoma de M\'{e}xico, University of Arizona, University of Colorado Boulder, University of Oxford, University of Portsmouth, University of Utah, University of Virginia, University of Washington, University of Wisconsin, Vanderbilt University, and Yale University;

\item The DES project. Funding for the DES Projects has been provided by the U.S. Department of Energy, the U.S. National
Science Foundation, the Ministry of Science and Education of Spain, the Science and Technology Facilities
Council of the United Kingdom, the Higher Education Funding Council for England, the National Center
for Supercomputing Applications at the University of Illinois at Urbana-Champaign, the Kavli Institute of
Cosmological Physics at the University of Chicago, the Center for Cosmology and Astro-Particle Physics
at the Ohio State University, the Mitchell Institute for Fundamental Physics and Astronomy at Texas A\&M
University, Financiadora de Estudos e Projetos, Fundação Carlos Chagas Filho de Amparo à Pesquisa do
Estado do Rio de Janeiro, Conselho Nacional de Desenvolvimento Científico e Tecnológico and the Min-
istério da Ciência, Tecnologia e Inovação, the Deutsche Forschungsgemeinschaft and the Collaborating
Institutions in the Dark Energy Survey.
The Collaborating Institutions are Argonne National Laboratory, the University of California at
Santa Cruz, the University of Cambridge, Centro de Investigaciones Energ\'eticas, Medioambientales y
Tecnol\'ogicas-Madrid, the University of Chicago, University College London, the DES-Brazil Consortium,
the University of Edinburgh, the Eidgenossische Technische Hochschule (ETH) Zurich, Fermi National
Accelerator Laboratory, the University of Illinois at Urbana-Champaign, the Institut de Ciències de l’Espai
(IEEC/CSIC), the Institut de Física d’Altes Energies, Lawrence Berkeley National Laboratory, the Ludwig-
Maximilians Universitat Munchen and the associated Excellence Cluster Universe, the University of Michi-
gan, NFS’s NOIRLab, the University of Nottingham, The Ohio State University, the University of Penn-
sylvania, the University of Portsmouth, SLAC National Accelerator Laboratory, Stanford University, the
University of Sussex, Texas A\&M University, and the OzDES Membership Consortium.

\item We are grateful to the Pristine collaboration for making available Pristine DR2 data.

\end{itemize}

\section{\gaia-related acronyms}\label{sec:acronyms}

\begin{table}[ht]
    \caption{Acronyms used in the paper.}
    \label{tab:acronyms}
    \centering
    \begin{tabular}{l p{4.5cm} l}
        \hline\hline
        Acronym & Description & See \\
        \hline
        ACS-WFC & Advanced Camera for Surveys -- Wide Field Channel & Sect.~\ref{sec:compa} \\
        BP & Blue Photometer & Sect.~\ref{sec:intro} \\
        DES & The Dark Energy Survey & Sect.~\ref{sec:compa}\\
        DES-Y6 & The Dark Energy Survey Six-Year Calibration Star Catalog & Sect.~\ref{sec:compa}\\
        DR & Data Release & Sect.~\ref{sec:intro} \\
        ESA & European Space Agency & Sect.~\ref{sec:intro} \\
        FWHM & Full Width at Half Maximum & Sect.~\ref{sec:companar} \\
       G, G$_{BP}$, G$_{RP}$ & Integrated \gaia magnitudes & Sect.~\ref{sec:intro} \\
        GSPC-DR4 &  Gaia DR4 Synthetic Photometry Catalogue  & Sect.~\ref{sec:intro}\\
        HST & Hubble Space Telescope & Sect.~\ref{sec:compa} \\
         IM & Instrument model & Sect.~\ref{sec:intro} \\
        JKC & Johnson-Kron-Cousins & Sect.~\ref{sec:compa} \\
        J-PAS & Javalambre Physics of the Accelerating Universe Astrophysical Survey & Sect.~\ref{sec:companar}\\
        PS1 & Panoramic Survey Telescope and Rapid Response System 1 & Sect.~\ref{sec:intro} \\
        RP & Red Photometer & Sect.~\ref{sec:intro}\\
        RS & Reference Sample & Sect.~\ref{sec:intro} \\
        RUWE & Renormalised Unit Weight Error & Sect.~\ref{sec:standa_u} \\
        SDSS & Sloan Digital Sky Survey & Sect.~\ref{sec:intro} \\
        SED & Spectral Energy Distribution & Sect.~\ref{sec:standa} \\
        SPS & Secondary Photometric Standard & Sect.~\ref{sec:intro} \\
        VS & Validating Sample & Sect.~\ref{sec:intro} \\
        XP  & BP and RP & Sect.~\ref{sec:intro} \\
        XPSP  & BP and RP Synthetic Photometry & Sect.~\ref{sec:intro} \\
        \hline
    \end{tabular}
    \tablefoot{Each acronym is also defined at its first occurrence in the paper.}
\end{table}

\end{appendix}

\end{document}